\documentclass[10pt,a4paper]{article}
\usepackage[margin=23mm,top=22mm,bottom=24mm,headheight=14pt,headsep=12pt]{geometry}
\usepackage[T1]{fontenc}
\usepackage{amsmath,amssymb,amsthm}
\usepackage{mathpazo}

\usepackage{graphicx,booktabs,tabularx,float}
\usepackage{algorithm,algpseudocode}
\usepackage{tikz}
\usetikzlibrary{positioning,arrows.meta,decorations.pathreplacing}
\usepackage[font=small,labelfont=bf,labelsep=period]{caption}
\usepackage[numbers,sort&compress]{natbib}
\usepackage{fancyhdr,placeins}
\usepackage[hyphens]{url}
\usepackage[unicode]{hyperref}
\definecolor{ink}{HTML}{163853}
\definecolor{link}{HTML}{13576E}
\hypersetup{colorlinks=true,linkcolor=link,citecolor=link,urlcolor=link,
  pdftitle={Policy-Constrained Query Placement at the Edge: A Catalog Architecture, Complexity Analysis, and Latency Trade-Offs},
  pdfauthor={Denys Tsomenko and Taras Panchenko}}
\graphicspath{{figures/}}
\newcolumntype{L}{>{\raggedright\arraybackslash}X}
\newtheorem{Theorem}{Theorem}
\newtheorem{Proposition}{Proposition}
\newtheorem{Corollary}{Corollary}
\theoremstyle{definition}
\newtheorem{Definition}{Definition}
\newtheorem{Hypothesis}{}

\newcommand{\statement}[2]{\par\medskip\noindent\textbf{#1.} #2\par}

\begin{document}
\thispagestyle{plain}
\begin{center}
{\LARGE\bfseries\color{ink}Policy-Constrained Query Placement at the Edge:\\[3pt]
A Catalog Architecture, Complexity Analysis,\\[3pt]
and Latency Trade-Offs\par}
\medskip
{\large \href{https://orcid.org/0009-0001-8053-826X}{Denys Tsomenko}\textsuperscript{*}
\quad and \quad \href{https://orcid.org/0000-0003-0412-1945}{Taras Panchenko}\par}
\medskip
Faculty of Computer Science and Cybernetics,\\
Taras Shevchenko National University of Kyiv, 03022 Kyiv, Ukraine\\[2pt]
{\small \textsuperscript{*}\href{mailto:denys.tsomenko@knu.ua}{\texttt{denys.tsomenko@knu.ua}}
\quad \href{mailto:taras.panchenko@knu.ua}{\texttt{taras.panchenko@knu.ua}}\par}
\medskip
{\small Author manuscript of the article published in \emph{Future Internet}
\textbf{18}(10), 543 (2026).\\[1pt]
\href{https://doi.org/10.3390/fi18100543}{doi:10.3390/fi18100543}
\quad\textcopyright\ 2026 the authors.
\href{https://creativecommons.org/licenses/by/4.0/}{CC BY 4.0}. Reformatted for arXiv.\par}
\end{center}
\medskip
\noindent{\color{ink}\rule{\linewidth}{0.6pt}}\par
\smallskip
\noindent\textbf{Abstract.} Edge databases must coordinate replica freshness, consistency requirements, and governance restrictions despite intermittent connectivity. This study specifies an Edge-Aware Database Management System (EA-DBMS) architecture centered on the Policy-Aware Distributed Edge Catalog (PADEC). Its architectural novelty within the reviewed literature is a shared metadata interface connecting these constraints to operator placement, local transaction admission, and reintegration. This design provides a basis for keeping permitted operations local during outages and combining authorized results across sites under explicit contracts. A worked example demonstrates how joint filtering rejects prohibited and stale candidates. The analysis formalizes policy-constrained operator placement and distinguishes NP-hard general cases from three subclasses admitting polynomial-time exact solutions. A reproducible analytical evaluation derives conditional latency trade-offs from published measurements, documented proxies, and explicit assumptions. At a 10 ms proxy catalog cost, local reads benefit in one of four paired network scenarios at the low end of the published execution-time range. Under baseline assumptions, reductive aggregation becomes beneficial above approximately 401 kB per window at a reduction factor of 0.189. In the modeled mixture, global coordination reduces the mean-latency advantage. The design targets industrial telemetry, disconnected local processing, and data-residency-constrained analytics, with catalog lookup cost and matched edge--cloud execution times as priorities for empirical evaluation.
\par\medskip
\noindent{\small\textbf{Keywords.} edge database; distributed catalog; edge computing; query optimization; operator placement; computational complexity; replication; consistency; data governance\par}
\smallskip
\noindent{\color{ink}\rule{\linewidth}{0.6pt}}\par

\section{Introduction}\label{sec:intro}

Conventional cloud-based database management systems (DBMSs) usually place storage, metadata management, query planning, and transaction coordination in datacenters. At the network edge, data originate from industrial machinery, smart-city sensors, mobile platforms, and cyber-physical systems whose requirements include low latency, limited bandwidth, data privacy, and operation during disconnection. Edge computing places computation and storage near these sources and their users, reducing dependence on remote datacenters \cite{shi2016edge,satyanarayanan2017emergence,varghese2016challenges}. Surveys of fog and edge architectures identify heterogeneity, resource constraints, failure handling, and geographic distribution as recurring challenges~\cite{bonomi2012fog,naha2018fog}.

Deploying storage or computation at the edge is only one part of an edge-aware DBMS. Local databases, caches, message brokers, and stream processors can reduce latency, but the architectural question is how to coordinate data ownership, replica freshness, consistency requirements, privacy constraints, operator placement, synchronization, and recovery. The cited descriptions of the systems reviewed in Section~\ref{sec:related} do not establish a shared DBMS-level interface covering this combination of concerns.

The proposed interface is an active distributed catalog. Beyond schemas, indexes, constraints, and statistics, it records partition ownership, replica freshness, consistency contracts, permitted data movement, resource availability, and admissible execution sites. These records inform query optimization, transaction admission, synchronization, and recovery. The importance of integrating governance into planning is supported by a study of compliance-augmented workloads: policy structure affects optimizer decisions, while enforcement through row-level security, security-barrier views, or query rewriting can add planning overhead \cite{pradhan2026compliance}.

The proposed \textit{Edge-Aware Database Management System}
(EA-DBMS) architecture follows this principle. Its central component, the \textit{Policy-Aware Distributed Edge Catalog} (PADEC), exposes metadata as an active control plane and represents the edge as a database execution domain with explicit autonomy contracts.

Two analyses are needed to assess this design. First, the planning problem induced by the catalog must be formalized, separating subclasses with polynomial-time exact solutions from general instances that require heuristics or more expensive exact search. Second, the conditions for a latency benefit must be quantified: proximity alone does not imply faster query execution. This paper develops both analyses.

Secure communication is a complementary requirement. For example, Tan et al. study cross-domain heterogeneous data aggregation with dynamic group key agreement in hybrid satellite networks \cite{tan2026crossdomain}. Related work also explores lattice-based signcryption for secure
data exchange in blockchain-enabled healthcare systems based on
the Internet of Things (IoT) \cite{sourav2026healthcare}. EA-DBMS assumes trusted catalog metadata and authorized communication; it does not propose a cryptographic protocol. Its contribution concerns how catalog-visible policies, freshness, and consistency constrain operator placement, local transaction admission, and reintegration.

\subsection*{Novelty and Contributions}\label{sec:novelty}

AnyLog uses a distributed catalog for federated planning \cite{abadi2020anylog,nawab2024tipping}; QueryGuard and compliant geo-distributed query processing incorporate governance constraints into plan selection \cite{xu2018queryguard,beedkar2021compliant}; and DBProxy specifies distinct cache-consistency properties \cite{amiri2003dbproxy}. The bounded review (Section~\ref{sec:priorart}) did not identify a documented integration of replica freshness, per-operation consistency class, and governance policy into one metadata interface shared by query optimization, transaction admission, and reintegration. PADEC specifies such an interface. The contribution is this architectural integration and the analysis it enables, rather than priority for any individual mechanism or a claim that a single physical catalog is the only way to implement it.

This paper presents the following contributions:

\begin{enumerate}
    \item a specification of PADEC and its shared role in planning, transaction admission, and reintegration, formalized as policy-constrained operator placement (PCOP) and illustrated by a worked catalog-to-placement example;
    \item a complexity characterization using standard reductions, separating feasibility from cost optimization, binding from slack capacities, and fixed from variable site counts; three exact subclasses and explicitly limited planning, routing, and reintegration guarantees;
    \item a reproducible analytical evaluation with per-parameter provenance, break-even conditions, work\-load-com\-po\-si\-tion bounds, and sensitivity analysis, yielding conditional deployment guidance and priorities for empirical validation.
\end{enumerate}

The contribution combines architectural specification, complexity analysis, and reproducible analytical evaluation. Appendix~\ref{sec:bench} defines the measurements needed to evaluate the proposed mechanisms in an implementation.

\FloatBarrier
\section{Related Work and Research Gap}\label{sec:related}

\subsection{Edge and Fog Computing}

Edge computing relocates computation and storage resources closer to end users, devices, and the original data sources. Processing data at the network edge, rather than transmitting all information to centralized cloud servers, is a defining characteristic of this paradigm according to Shi et al. \cite{shi2016edge}. The requirement for low-latency response, bandwidth conservation, and context-aware services is identified by Satyanarayanan as a primary driver for its development \cite{satyanarayanan2017emergence}. Varghese et al. offer a complementary perspective, viewing edge computing as a means to leverage the often underutilized computational capacity present in nodes at the network periphery \cite{varghese2016challenges}. The related concept of fog computing introduces an additional architectural tier positioned between end devices and cloud infrastructure \cite{bonomi2012fog,naha2018fog}. A recent systematic review examining edge, cloud, and hybrid architectures for the Internet of Things confirms this functional separation: localized data processing minimizes latency and enhances privacy, whereas the cloud continues to provide superior scalability and operational flexibility \cite{andriulo2024edgecloud}.

For DBMS design, the primary implication concerns the treatment of physical data location as a core architectural variable. Traditional database systems typically perform optimization within the stable confines of single clusters or datacenters. The edge environment, by contrast, introduces intermittent connectivity, limited storage capacities, heterogeneous processors, device mobility, localized privacy restrictions, and multiple administrative domains. Each of these factors necessitates deliberate consideration within catalog management, query planning, transaction handling, and recovery procedures.

\subsection{Measured Behavior of Edge Deployments}\label{sec:measured}

Since the analytical model developed in Section~\ref{sec:querypath} is parameterized from published measurement data, documented proxy metrics, and explicit foundational assumptions, this section reviews the relevant empirical literature rather than treating edge latency as an unexamined presumption.

Empirical large-scale measurement studies confirm the edge advantage exists but is constrained in its extent. Xu et al. measured public edge platforms across 41 cities, reporting median round-trip times (RTTs) to the nearest edge site of 10.5 ms over Wi-Fi, 34.2 ms over Long-Term Evolution (LTE), and 10.4 ms over 5G. The corresponding nearest-cloud RTTs are approximately $1.89\times$, $1.42\times$, and $1.35\times$ these edge RTTs on the same access technology; the same study reports mean 5G uplink and downlink bandwidths of 52 Mbps and 497 Mbps, respectively \cite{xu2021edge}. Analysis by Charyyev et al. indicates that 58\% of end users can reach a proximate edge server within 10 ms, whereas individual cloud providers achieve this low-latency reach for only 3--21\% of users \cite{charyyev2020latency}. In a study probing 189 cloud regions from up to 8500 vantage points, Corneo et al. categorized countries based on the minimum RTT required to reach any cloud datacenter: 45 countries were placed in the sub-10 ms band, with 53 falling into the 40--100 ms band \cite{corneo2021clouds}. Ingabire et al. derived an approximately linear distance--latency relationship of 2 ms per 100 km, with a fitted regression intercept of 8.45 ms, noting that this intercept is a property of the statistical fit rather than an empirically observed minimum latency floor \cite{ingabire2024clearing}. Fezeu et al. decomposed commercial 5G latency, measuring end-to-end RTTs of 17.27 ms to an in-operator multi-access edge computing (MEC) site, 38.15 ms to a Local Zone, and 44.08 ms to a standard cloud region \cite{fezeu2023mmwave}.

Pipan et al. present ping RTT measurements of 20.44 ms (5G standalone) and 54.39 ms (non-standalone), alongside uplink goodput spanning 0.1 to 19.5 Mbps based on application protocol, against a maximum iperf3 throughput using the Transmission Control Protocol (TCP) of 90--130 Mbps \cite{pipan2026performance}.

Two resulting observations emerge, each imposing constraints on any architecture promoting edge benefits. First, the wide-area latency term that edge locality eliminates is generally capped at tens of milliseconds. Sub-millisecond 5G figures typically refer to physical-layer, one-way results from ultra-reliable low-latency communication (URLLC) prototypes; for instance, Ansari et al. report a median below 0.8 ms for a URLLC setup, but 3.7--6.9 ms one-way for equivalent messages under a commercial mobile-broadband configuration \cite{ansari2022performance}, with application-level round-trip latencies higher still. Second, edge nodes are closer but not faster: execution times for simple aggregation queries on a Raspberry Pi 4 range from 15 to 81 ms across four DBMSs \cite{grzesik2020comparative}. In contrast, embedded analytical engines complete comparable queries in single-digit to tens of milliseconds \cite{kohn2022duckdbwasm}, while a read-only transaction on the datacenter side consumes 1.3--1.4 ms \cite{corbett2012spanner}. Determining whether edge-local execution provides an advantage is thus a quantitative problem, which Section~\ref{sec:numerical} addresses for the proposed model.

\subsection{Edge Storage, Time-Series, and IoT Databases}

Edge storage architectures facilitate low-latency data access in proximity to end users or devices. The decentralized design of EdgeKV incorporates replication and strong consistency, with performance assessed using workloads derived from the Yahoo! Cloud Serving Benchmark (YCSB) \cite{sonbol2020edgekv,cooper2010ycsb}. Yet a simple key-value interface does not constitute a full database management system. Many industrial edge workloads predominantly involve time-series data. Apache IoTDB is engineered for industrial IoT time-series data, supporting edge--cloud collaboration, comprehensive time-series query semantics, and synchronization utilities \cite{wang2020iotdb,wang2023iotdb}. TS-Cabinet proposes a hierarchical storage solution for cloud-edge-end time-series databases \cite{cui2023tscabinet}, while Apache TsFile specifies an IoT-native time-series file format compatible with both edge and cloud deployments \cite{zhao2024tsfile}. CompressIoTDB enables query execution directly on compressed data series \cite{tang2025improving}. EdgeDB is architected as a single-node time-series store for edge servers that must ingest high-frequency sensor streams \cite{yang2019edgedb}. VergeDB dynamically selects compression strategies based on the intended analytics task and the prevailing constraints of compute, storage, and bandwidth \cite{paparrizos2021vergedb}. ModelarDB provides uniform management of model-compressed time series across the edge-to-cloud continuum, operating within user-defined error bounds \cite{jensen2023modelardb}.

These systems address important edge-storage and analytics requirements. Their cited descriptions do not establish the joint exposure of replica freshness, consistency classes, and governance restrictions through an interface shared by planning, transaction admission, and reintegration.

\subsection{Distributed and Hybrid Query Processing Across Tiers}

Hybrid query processing allows operators to execute where data and compute resources are most suitable. MotherDuck exemplifies this in a client--cloud analytical environment: local and cloud DuckDB engines cooperate within a single query, with bridge operators transferring intermediate results between the two execution sites \cite{atwal2024motherduck}. TorqueDB distributes temporal queries across data residing on edge devices, employing fog-hosted block metadata and Bloom-filter indexes to place ingestion and execution tasks while intentionally avoiding cloud infrastructure \cite{garg2020torquedb}. DBProxy caches query results at edge-of-network application servers and uses query containment against a local catalog to decide between local and origin execution \cite{amiri2003dbproxy}. Zhao et al. propose a cloud--edge--device collaborative execution framework built on a collaborative scan operator that accesses a globally unified data directory \cite{zhao2025cedscan}, while Ma et al. investigate cloud--edge collaborative processing
of large Resource Description Framework (RDF) graphs using SPARQL
(SPARQL Protocol and RDF Query Language) \cite{ma2026sparql}. As Section~\ref{sec:complexity} demonstrates, generalizing two-site hybrid execution to multi-site edge placement represents a shift in complexity rather than a simple scaling of the problem instance.

\subsection{Policy-Aware Query Processing and Governance}\label{sec:relpolicy}

The concept of policy-aware query planning is an established area of inquiry, making this the dimension where the present novelty claim is most constrained. For instance, QueryGuard assigns privacy levels to edge nodes and data items, subsequently pruning plan candidates that violate these privacy rules during enumeration, which occurs prior to pruning based on latency metrics \cite{xu2018queryguard}. Beedkar and colleagues develop geo-distributed query plans designed to adhere to regulatory constraints concerning cross-border data transfers \cite{beedkar2021compliant}. The Data Station system integrates governance policy as a first-class construct within a data platform, controlling the execution of computations via a trusted escrow mechanism \cite{xia2022datastation}. In a separate study, Pradhan et al. quantify the performance cost associated with enforcing compliance policies through traditional mechanisms within a relational optimizer, concluding that the structure of the policy itself significantly influences optimizer decisions and overall system performance \cite{pradhan2026compliance}. The cited descriptions do not establish an integration of governance, replica freshness, and consistency-class metadata shared by query placement, transaction admission, and reintegration after disconnection.

\subsection{Operator Placement and Its Complexity}\label{sec:relplacement}

Deciding where each operator should execute represents a classic problem in distributed databases \cite{kossmann2000state}, while its counterpart in query-plan shape---selecting an optimal join order---is already NP-hard \cite{ibaraki1984optimal}. Placement introduces a second, independent dimension of computational hardness. Stone demonstrated that assigning program modules across \textit{two} processors to minimize combined execution and inter-module communication cost can be reduced to a maximum-flow computation, making it polynomially solvable; for three or more processors, he provided only partial results and no efficient general algorithm~\cite{stone1977multiprocessor}. The general case aligns with the multiterminal cut problem, which is polynomially solvable for two terminals but NP-hard---specifically MAX SNP-hard, thus precluding any polynomial-time approximation scheme unless $\mathrm{P}=\mathrm{NP}$---for every fixed number of terminals $k \ge 3$ on general graphs \cite{dahlhaus1994complexity}. Within the streaming context, Cardellini et al.\ established that optimal distributed stream-processing placement is NP-hard \cite{cardellini2016optimal}, a finding their subsequent work restated and extended through heuristic approaches \cite{nardelli2019efficient}. Separately, Heinrich et al.\ addressed edge--cloud operator placement from a cost-model perspective, developing a zero-shot cost model designed to predict execution cost on previously unseen hardware \cite{heinrich2024costream}.

The contribution presented here does not introduce a novel hardness technique but rather formalizes an observation detailed in Section~\ref{sec:complexity}: the catalog dimensions defined by PADEC correspond precisely to these established classical structures. Privacy labels and data ownership translate directly into per-operator site restrictions, edge resource limits map to capacity constraints, and the number of candidate execution sites aligns with the terminal count.

\subsection{Evaluation Methodology in Edge Data Management}

Analysis and simulation can evaluate edge architectures before deployment; iFogSim, for example, provides a parameterized environment for studying resource management and placement \cite{gupta2017ifogsim}. This study uses closed-form analysis to derive explicit deployment conditions. Each parameter is labeled by its evidence basis: eight are direct measurements of the modeled construct, four are proxies, and four are assumptions. The accompanying scripts reproduce the numerical evaluation in Section~\ref{sec:numerical}.

\subsection{Research Gap and Prior-Art Comparison}\label{sec:priorart}

A recent survey of database systems within edge and fog computing environments concludes that current designs tackle issues of latency, connectivity, privacy, energy, and scalability through mechanisms specific to each system, rather than via a unified database abstraction \cite{ferreira2024databases}. Table~\ref{tab:priorart} provides a concrete instantiation of that assessment for the systems most closely related to the present claims, evaluating them against the seven properties integrated by EA-DBMS.

\textit{Search scope.} This comparative survey was compiled in July 2026 using the systems identified in the prior survey section, drawn from CIDR, SIGMOD, PVLDB, ICDE, and EDBT conference proceedings spanning 2018 to 2026, and supplemented by targeted keyword searches for edge database catalogs, metadata control planes, policy-aware query placement, and data-residency-aware optimization. The search is deliberately bounded rather than exhaustive; consequently, the novelty statement detailed in Section~\ref{sec:intro} (Novelty and Contributions) represents its direct outcome. Specifically, the cited descriptions do not document the full conjunction of properties under investigation. An undocumented feature is not evidence that a system lacks it.

\begin{table}[!htbp]
\centering\small
\caption{Prior-art comparison on the seven properties EA-DBMS combines: (a) distributed catalog spanning edge and cloud; (b) declarative query interface; (c) catalog-driven cross-tier placement; (d) per-partition or per-operation consistency classes; (e) replica freshness exposed to the query layer; (f) governance policy in metadata, enforced at planning time; (g) disconnected operation with an explicit reintegration protocol. For prior systems: Y = documented, P = partially documented, ? = not established by the cited description. D = specified design coverage for EA-DBMS, not an implemented or benchmarked capability.}\label{tab:priorart}
\begin{tabularx}{\textwidth}{Xccccccc}
\toprule
\textbf{System} & \textbf{(a)} & \textbf{(b)} & \textbf{(c)} & \textbf{(d)} & \textbf{(e)} & \textbf{(f)} & \textbf{(g)} \\
\midrule
AnyLog \cite{abadi2020anylog,nawab2024tipping} & Y & Y & P & ? & ? & P & P \\
QueryGuard \cite{xu2018queryguard} & P & Y & Y & ? & ? & Y & ? \\
Compliant geo-distributed query processing \cite{beedkar2021compliant} & P & Y & Y & ? & ? & Y & ? \\
MotherDuck \cite{atwal2024motherduck} & P & Y & P & ? & ? & ? & ? \\
Cloud--edge--device collaborative scan \cite{zhao2025cedscan} & P & Y & P & ? & ? & ? & ? \\
TorqueDB \cite{garg2020torquedb} & P & Y & P & ? & ? & ? & ? \\
DBProxy \cite{amiri2003dbproxy} & P & Y & P & P & P & ? & ? \\
ModelarDB \cite{jensen2023modelardb} & P & Y & ? & ? & ? & ? & ? \\
VergeDB \cite{paparrizos2021vergedb} & ? & ? & ? & ? & ? & ? & ? \\
EdgeDB \cite{yang2019edgedb} & ? & ? & ? & ? & ? & ? & ? \\
EdgeKV \cite{sonbol2020edgekv} & P & ? & ? & ? & ? & ? & ? \\
Data Station \cite{xia2022datastation} & ? & Y & ? & ? & ? & Y & ? \\
\midrule
EA-DBMS (specified design) & D & D & D & D & D & D & D \\
\bottomrule
\end{tabularx}
\end{table}

The closest comparisons are AnyLog, QueryGuard, and compliant geo-distributed query processing. AnyLog documents a distributed catalog and federated planning, while the latter two explicitly incorporate policy into planning. The cited descriptions do not establish the complete PADEC combination of consistency-class metadata, query-visible replica freshness, and disconnected reintegration. Table~\ref{tab:priorart} records this documentation boundary; it is not a benchmark, an exhaustive feature audit, or evidence that those systems could not be extended to expose the same interface.

The gap does not reflect a lack of edge storage, analytics, synchronization, or policy-aware planning. Instead, it stems from the absence of a unified DBMS control plane. In such a plane, placement, consistency, freshness, privacy, synchronization, and resource constraints would be jointly visible to both the query optimizer and the transaction manager. EA-DBMS addresses this specific gap by specifying PADEC as a proposed metadata control plane.

\textit{What the combination enables.} The proposed design connects three stages of a common database workflow. A declarative query uses the distributed catalog to identify candidate execution sites; the planning algorithm of Section~\ref{sec:algorithms} jointly checks governance, freshness, and consistency before evaluating placement costs. During disconnection, the same metadata representation supports C0/C1 transaction admission under the valid local contracts specified in Section~\ref{sec:consistency}. After reconnection, the reintegration algorithm of Section~\ref{sec:algorithms} applies the updated catalog before re-evaluating outgoing records, quarantining restricted updates and advancing the acknowledgment watermark. The integration therefore connects decisions about where computation may run, which local operations may proceed, and which updates may subsequently be shared. Section~\ref{sec:worked} illustrates the contribution of joint filtering. These mechanisms specify a common decision interface; their implementation need not reside in a single physical catalog service.

\FloatBarrier
\section{Materials and Methods}\label{sec:methods}

\subsection{Study Scope}

This study adopts an architecture-design, complexity-theoretic, and analytical-evaluation methodology. The analytical evaluation derives the conditions under which the proposed mechanisms provide benefits and connects each prediction to a measurable quantity in the validation protocol of Appendix~\ref{sec:bench}. The methodological framework comprises five core activities.
First, DBMS-centric requirements are derived from established
edge-computing constraints. Second, the operator placement problem
induced by an edge-aware system catalog is formalized. Third,
analytical models are specified for query and write execution paths,
with explicit assumptions and parameters obtained from published
measurements, documented proxies, or declared assumptions. Fourth,
the architecture and its algorithms are specified in
Section~\ref{sec:architecture}. Fifth, the proposal is evaluated
through requirement traceability, formal complexity analysis,
numerical evaluation, and illustrative scenarios in
Section~\ref{sec:results}. A separate appendix specifies future validation work. The reported results comprise architectural specifications, complexity characterizations, and conditional numerical predictions.

\subsection{Deployment Assumptions}

EA-DBMS utilizes a four-tier deployment model, as specified in Table~\ref{tab:tiers}. While a practical deployment may not implement every tier, this model provides a consistent framework for architectural analysis.

\begin{table}[!htbp]
\centering\small
\caption{Deployment tiers assumed by EA-DBMS.}\label{tab:tiers}

\begin{tabularx}{\textwidth}{lLL}
\toprule
\textbf{Tier} & \textbf{Examples} & \textbf{Role in EA-DBMS} \\
\midrule
Device tier & Sensors, controllers, mobile clients, embedded systems & Data production, simple local interaction, optional buffering \\
Edge tier & Gateways, industrial PCs, local servers, micro-datacenters & Local DBMS execution, local storage, local catalog cache, local transactions \\
Regional tier & Metropolitan edge, factory control center, campus server & Cross-edge aggregation, regional catalog view, coordination inside a local domain \\
Cloud tier & Datacenter, managed cloud, central analytics platform & Global catalog, long-term storage, historical analytics, policy management \\
\bottomrule
\end{tabularx}

\end{table}

\subsection{Design Requirements}

The system architecture is designed to meet the eight core requirements detailed in Table~\ref{tab:reqs}.

\begin{table}[!htbp]
\centering\small
\caption{DBMS-centered requirements for an edge-aware database architecture.}\label{tab:reqs}

\begin{tabularx}{\textwidth}{lX}
\toprule
\textbf{Requirement} & \textbf{Description} \\
\midrule
R1 Local autonomy & Edge nodes must execute local reads and policy-permitted local writes without continuous cloud connectivity. \\
R2 Declarative query support & The DBMS should expose a declarative query interface, preferably SQL or a SQL-like language, rather than only key-value operations. \\
R3 Distributed metadata & Schema, partition maps, data ownership, replica state, statistics, and consistency policies must be available through a distributed catalog. \\
R4 Locality-aware query planning & The optimizer must reason about data location, edge resource capacity, network cost, and policy constraints. \\
R5 Policy-driven consistency & The system must support local ACID transactions, asynchronous replication, bounded-staleness reads, and strong coordination where required. \\
R6 Synchronization and conflict handling & Edge nodes must synchronize updates after disconnection and detect conflicts through versioned metadata. \\
R7 Recovery under intermittent connectivity & Edge nodes must recover local state, replay logs, and rejoin synchronization after failures. \\
R8 Governance and security & Access control, audit trails, privacy constraints, and data-locality policies must be represented in the DBMS layer. \\
\bottomrule
\end{tabularx}

\end{table}

\subsection{Notation and Units}

The notation used in this work is summarized in Table~\ref{tab:notation}. All latency symbols represent \textit{round-trip} times. Throughout the equations, time is expressed in seconds and bandwidth in bit\,s$^{-1}$. Each size symbol corresponds to the quantity of \textit{bits transmitted over the network}---the actual bits on the wire following any compression---ensuring that a term of the form $S/B$ yields a time value. For the numerical evaluation, reported times are in milliseconds and transferred data volumes use SI units for kilobytes and megabytes ($10^3$ and $10^6$ bytes).

\begin{table}[!htbp]
\centering\small
\caption{Notation.}\label{tab:notation}

\begin{tabularx}{\textwidth}{lX}
\toprule
\textbf{Symbol} & \textbf{Meaning} \\
\midrule
$D=\{P_1,\dots,P_n\}$ & set of logical partitions \\
$N = N_d \cup N_e \cup N_r \cup N_c$ & execution sites in the device, edge, regional, and cloud tiers \\
$M(P_i)$ & PADEC metadata record of partition $P_i$, Equation~(\ref{eq:meta}) \\
$O=\{o_1,\dots,o_k\}$, $E$ & operators of a query plan and the directed dataflow edges between them; $E \subseteq O \times O$, at most one edge per ordered pair \\
$A(o) \subseteq N$ & sites at which operator $o$ may legally execute (policy-derived) \\
$\gamma$ & number of resource dimensions (CPU, memory, storage, \ldots); $\gamma = 1$ unless stated \\
$r(o)$, $R(n)$ & $\gamma$-dimensional resource demand of operator $o$; resource capacity of site $n$ \\
$w(o,n)$ & execution cost of operator $o$ at site $n$ \\
$c(n,n')$ & communication cost coefficient from site $n$ to site $n'$; not assumed symmetric \\
$d(o,o')$ & data volume transferred from operator $o$ to operator $o'$, aggregated over all logical flows in that direction; $0$ if no edge runs that way \\
$\pi : O \rightarrow N$ & placement (assignment of operators to sites) \\

$B$ & cost bound of the PCOP decision problem, Definition~\ref{def:pcop} \\
$L_{de}$, $L_{dc}$ & device--edge and inter-datacenter round-trip latencies \\
$L^{\mathrm{inc}}_{ec}$ & \textit{paired client-side increment}: client-to-cloud minus client-to-edge round-trip latency. Used only in the read comparison, whose two paths differ by exactly this amount \\

\bottomrule
\end{tabularx}
\end{table}

\begin{table}[!htbp]
\ContinuedFloat\centering\small
\caption{\textit{Cont.}}

\begin{tabularx}{\textwidth}{lX}
\toprule
\textbf{Symbol} & \textbf{Meaning} \\
\midrule

$L^{\mathrm{tr}}_{ec}$ & \textit{edge-to-cloud transport} round-trip latency: the round trip a payload takes between an edge site and a cloud region. Used in the aggregation and synchronization paths and as the ingress-to-coordinator segment of the coordinated write path, Equation~(\ref{eq:c3}). Not equal to $L^{\mathrm{inc}}_{ec}$ in general \\
$B_{ec}$ & edge-site-to-cloud uplink bandwidth \\
$B_{cd}$, $B_{ed}$ & cloud-to-client and edge-to-client downlink bandwidths, each carrying the result payload back to the client along the path that produced it \\
$S_{\mathrm{raw}}$, $S_{\mathrm{partial}}$, $S_{\mathrm{result}}$, $S_{\mathrm{log}}$ & raw, locally reduced, final result, and synchronization-log sizes, in bits on the wire \\
$\rho = S_{\mathrm{partial}}/S_{\mathrm{raw}}$ & local reduction factor \\
$\alpha$ & common compression factor applied on both compared paths \\
$T_{\mathrm{local}}$, $T_{\mathrm{cloud}}$, $T_{\mathrm{merge}}$ & edge, remote, and merge execution times \\
$T_{\mathrm{cat}}$ & incremental PADEC-specific critical-path overhead beyond the underlying execution-time input (assumption A2) \\
$T_{\mathrm{commit}}$, $T_{\mathrm{batch}}$, $T_{\mathrm{apply}}$, $T_{\mathrm{coord}}$ & local commit, synchronization batching, remote apply, and non-wide-area coordination times \\
$\kappa$ & number of wide-area message rounds required by the coordination protocol \\
$\beta$ & staleness bound, in catalog epochs, admitted by a bounded-staleness read \\
$\varphi$ & share of workload operations requiring globally coordinated consistency \\
\bottomrule
\end{tabularx}

\end{table}

\subsection{Formal Problem Definition}\label{sec:formal}

A distributed edge database is defined as a collection of logical partitions.

\begin{equation}
D = \{P_1, P_2, \ldots, P_n\},
\end{equation}

\noindent Execution sites for these partitions are distributed across the device, edge, regional, and cloud tiers.

\begin{equation}
N = N_d \cup N_e \cup N_r \cup N_c.
\end{equation}

For every partition $P_i$, PADEC manages a corresponding metadata record.

\begin{equation}\label{eq:meta}
\begin{split}
M(P_i) = \{\,&\text{owner},\ \text{replicas},\ \text{freshness},\ \text{consistency},\\
&\text{privacy},\ \text{syncEpoch},\ \text{schemaVersion},\ \text{resourceProfile}\,\}.
\end{split}
\end{equation}

When presented with a query $Q$, the database management system must generate an execution plan.

\begin{equation}
\mathit{Plan}(Q) = \{op_1@n_1,\ op_2@n_2,\ \ldots,\ op_k@n_k\},
\end{equation}

\noindent In this plan, $op_i$ denotes a logical or physical operator and $n_i \in N$ specifies its assigned execution site. Any valid plan must adhere to the constraints derived from system metadata.

\begin{equation}
\mathit{Plan}(Q) \models \mathit{Policy}(M),
\end{equation}

\noindent The objective is to minimize the execution cost while satisfying constraints related to data freshness, consistency, privacy, and resource availability.

\begin{align}
&\mathit{Cost}(\mathit{Plan}(Q)) \rightarrow \min, \\
&\mathit{Freshness}(\mathit{Plan}(Q)) \leq \mathit{Bound}(Q), \\
&\mathit{Consistency}(\mathit{Plan}(Q)) \in \mathit{Admissible}(Q), \\
&\mathit{Privacy}(\mathit{Plan}(Q)) \neq \mathit{Violation}, \\
&\mathit{Resources}(n_i) \geq \mathit{Demand}(op_i) \quad \forall i \in \{1,\ldots,k\}.
\end{align}

Consequently, query optimization in an EA-DBMS is not strictly cost-based; it is additionally constrained by policy and must account for system autonomy. The formal decision problem is defined in Definition~\ref{def:pcop}, with its computational complexity analyzed in Section~\ref{sec:complexity}. This problem relies on two specific metadata components, governance metadata ($M_G$) and resource metadata ($M_\Xi$), which are formally specified in Section~\ref{sec:padec}.

\begin{Definition}[Policy-Constrained Operator Placement, PCOP]\label{def:pcop}
An instance consists of an operator graph $G=(O,E)$ with $E \subseteq O \times O$ a set of directed dataflow edges---so at most one edge per \textit{ordered} pair, while the antiparallel pairs $(o,o')$ and $(o',o)$ are distinct and may both be present---and volumes $d(o,o') \ge 0$ for $(o,o') \in E$, extended by $d(o,o') = 0$ whenever $(o,o') \notin E$. Several logical flows between the same ordered pair of operators are aggregated into the single volume $d(o,o')$, so $G$ is a simple digraph and no edge multiplicity is needed anywhere below; a set of sites $N$ with resource capacities $R(n) \in \mathbb{Q}^{\gamma}_{\ge 0}$; operator demands $r(o) \in \mathbb{Q}^{\gamma}_{\ge 0}$; admissible-site sets $A(o) \subseteq N$; execution costs $w(o,n) \in \mathbb{Q}_{\ge 0}$; communication coefficients $c(n,n') \in \mathbb{Q}_{\ge 0}$ with $c(n,n)=0$ and not assumed symmetric; and a bound $B \in \mathbb{Q}_{\ge 0}$. The question is whether a placement $\pi : O \rightarrow N$ exists such that
\begin{align}
&\pi(o) \in A(o) && \forall o \in O, \label{eq:pcop-policy}\\
&\textstyle\sum_{o \,:\, \pi(o)=n} r(o) \le R(n) && \forall n \in N, \label{eq:pcop-cap}\\
&\textstyle\sum_{o \in O} w(o,\pi(o)) + \sum_{(o,o') \in E} d(o,o')\, c(\pi(o),\pi(o')) \le B. \label{eq:pcop-cost}
\end{align}
Constraint~(\ref{eq:pcop-policy}) encodes the privacy, freshness, and consistency metadata of PADEC: $A(o)$ is the set of sites whose execution domain the governance metadata $M_G$ admits for the inputs of $o$, intersected with the sites whose replica freshness and consistency class satisfy $Q$. Constraint~(\ref{eq:pcop-cap}) encodes the resource metadata $M_\Xi$, and~(\ref{eq:pcop-cost}) the cost model. Capacities are \textit{slack} in an instance if $R(n) \ge \sum_{o \in O} r(o)$ for every site $n$, so that~(\ref{eq:pcop-cap}) holds for every placement, and \textit{binding} otherwise. Unless stated, $|N|$ is part of the input.
\end{Definition}

\paragraph{Scope of admissibility.}
The guarantees below concern a fixed, trusted catalog snapshot and policies that can be compiled into independent operator--site predicates, hence into the sets $A(o)$. They do not cover arbitrary governance rules: constraints coupling two placements, path-dependent transfers, output-content restrictions, and cross-query budgets require additional constraints or a richer model. Catalog-epoch lag is a snapshot-relative metadata measure, not a wall-clock or record-version staleness bound without an explicit publication discipline. Predicate evaluation is assumed to be constant-time after metadata preparation; policy compilation and acquisition of a sufficiently fresh snapshot are outside the stated $O(k|N|)$ filter bound. Unknown metadata must not be treated as satisfying a requested contract.

\subsection{Worked Example: From PADEC to Placement}\label{sec:worked}
Consider one read operator $o$ and sites $E_1$, $E_2$, and $C$. The request permits a lag of $\beta=2$ catalog epochs relative to a verified reference epoch $e_{\mathrm{ref}}=12$. All three sites satisfy the requested C2 consistency requirement; their governance status, replica epochs, and execution costs are shown in Table~\ref{tab:worked}. Costs are arbitrary units for illustration, not measured query latencies.

\begin{table}[!htbp]
\centering\small
\caption{Synthetic catalog snapshot for one operator.}\label{tab:worked}
\begin{tabularx}{\textwidth}{lXXX}
\toprule
\textbf{Site} & \textbf{Allowed by Policy} & \textbf{Replica Epoch} & \textbf{Execution Cost} \\
\midrule
$E_1$ & Yes & 12 & 6 \\
$E_2$ & Yes & 9 & 3 \\
$C$ & No & 12 & 1 \\
\bottomrule
\end{tabularx}
\end{table}

Cost alone selects $C$, violating policy. Policy filtering alone selects $E_2$, whose epoch lag is $12-9=3>2$. Joint filtering leaves $A(o)=\{E_1\}$, forcing the placement. With resource demand $r(o)=2$, capacity $R(E_1)=3$, and cost bound $B=6$, all PCOP constraints hold. Reducing $R(E_1)$ to 1 makes placement infeasible because no alternative site is admissible. If the required reference epoch cannot be verified, routing reports that the contract is unavailable; it cannot infer current global freshness from a cached epoch. The accompanying check enumerates these choices. This example demonstrates the semantics of the metadata interface, not its performance, novelty over all alternatives, or distributed transaction correctness.

\subsection{Architecture-Level Hypotheses}\label{sec:hyp}

The proposed architecture is evaluated against five specific hypotheses. These statements are not empirical findings but rather define the core claims that a subsequent implementation must validate. Section~\ref{sec:hypstatus} documents the current status of each hypothesis as established within this paper.

\begin{Hypothesis}
\textbf{Locality hypothesis.} If a query accesses edge-owned data and PADEC confirms that the required schema, partition, and freshness metadata are locally available, the query can execute without an edge--cloud round trip.
\end{Hypothesis}

\begin{Hypothesis}
 \textbf{Transfer-reduction hypothesis.} If an edge-local operator reduces raw data of size $S_{\mathrm{raw}}$ to a partial result of size $S_{\mathrm{partial}} \ll S_{\mathrm{raw}}$, hierarchical query execution reduces wide-area transfer volume.
\end{Hypothesis}

\begin{Hypothesis}
\textbf{Autonomy hypothesis.} An operation belonging to a local or asynchronously replicated consistency class can be admitted and committed during cloud disconnection under a pre-authorized local contract that remains valid for that period, with the required local durability and conflict-handling rules specified in Section~\ref{sec:consistency}.
\end{Hypothesis}

\begin{Hypothesis}
 \textbf{Governance hypothesis.} If privacy and retention constraints are represented in PADEC, the optimizer can reject plans that would move restricted raw data outside its permitted execution domain.
\end{Hypothesis}

\begin{Hypothesis}
\textbf{Reintegrability hypothesis.} If catalog epochs, synchronization logs, and replica freshness metadata are versioned, a disconnected edge node can rejoin the system through deterministic catalog comparison, log exchange, conflict detection, and freshness update.
\end{Hypothesis}

\subsection{Analytical Query-Path Model}\label{sec:querypath}

Let $L_{de}$ represent the latency for a round trip between the device and the edge. The following two distinct wide-area latencies are defined and must remain distinct. $L^{\mathrm{inc}}_{ec}$ denotes the \textit{paired client-side increment}, which is the client's round-trip latency to the cloud minus its round-trip latency to the edge. This measure is required for the read comparison, as the two read paths differ precisely by this value. Meanwhile, $L^{\mathrm{tr}}_{ec}$ is the \textit{edge-to-cloud transport} round-trip latency that a payload physically experiences. This second latency is necessary for modeling the aggregation and synchronization paths, and it also represents the latency for conveying a coordinated write from its edge ingress to the first coordinator in Equation~(\ref{eq:c3}). These two latencies are identical only when the client-to-edge segment forms a prefix of the client-to-cloud path without extra routing, a condition not assured by measurement. Define $B_{ec}$ as the uplink bandwidth from the edge site to the cloud, while $B_{cd}$ and $B_{ed}$ are the downlink bandwidths from cloud to client and edge to client, respectively. Both read paths deliver an identical result to the same client; therefore, the data transfer cost is accounted for along the actual path used for the transmission.

The raw data size is denoted $S_{\mathrm{raw}}$. After local filtering or aggregation, the partial result size is $S_{\mathrm{partial}} = \rho S_{\mathrm{raw}}$, and the final result size is $S_{\mathrm{result}}$. The model also includes $T_{\mathrm{local}}$ for local query execution time, $T_{\mathrm{cloud}}$ for remote query execution time, $T_{\mathrm{cat}}$ for incremental PADEC-specific overhead on the critical path, and $T_{\mathrm{merge}}$ for the result merge time. Assumption A2 specifies how these timing components are separated.

A read operation executed entirely in the cloud on data generated at the edge is approximated by the following model:

\begin{equation}\label{eq:readcloud}
T^{\mathrm{read}}_{\mathrm{cloud}} = L_{de} + L^{\mathrm{inc}}_{ec} + T_{\mathrm{cloud}} + \frac{S_{\mathrm{result}}}{B_{cd}},
\end{equation}

In contrast, executing the read locally at the edge requires the following components:

\begin{equation}\label{eq:readedge}
T^{\mathrm{read}}_{\mathrm{edge}} = L_{de} + T_{\mathrm{cat}} + T_{\mathrm{local}} + \frac{S_{\mathrm{result}}}{B_{ed}}.
\end{equation}

Equation~(\ref{eq:readedge}) deviates from the typical formulation of this comparison by explicitly accounting for catalog access on the critical path, a cost inherent to catalog-centric architectures for every query. When PADEC verifies edge ownership, local freshness, and policy compliance, the resulting query plan excludes the wide-area latency term $L^{\mathrm{inc}}_{ec}$ (supporting hypothesis H1). Determining whether this exclusion actually yields a performance improvement is a distinct quantitative problem, which Section~\ref{sec:readpath} addresses.

For aggregation queries spanning multiple edge locations, a cloud-only strategy must transfer all raw data on the uplink:

\begin{equation}\label{eq:aggcloud}
T^{\mathrm{agg}}_{\mathrm{cloud}} = \max_{e} \left(L^{\mathrm{tr}}_{ec} + \frac{S_{\mathrm{raw},e}}{B_{ec}}\right) + T_{\mathrm{cloud}},
\end{equation}

The EA-DBMS strategy, however, performs local partial aggregation before transmission:

\begin{equation}\label{eq:aggedge}
T^{\mathrm{agg}}_{\mathrm{edge}} = \max_{e} \left(T_{\mathrm{local},e} + T_{\mathrm{cat}} + L^{\mathrm{tr}}_{ec} + \frac{\rho\, S_{\mathrm{raw},e}}{B_{ec}}\right) + T_{\mathrm{merge}}.
\end{equation}

\subsubsection*{Assumptions of the Query-Path Model}\label{sec:modelassum}

The analysis rests on seven explicit assumptions, which are stated here rather than left implicit. Assumption A1 is presented separately for the two comparisons it governs, as they do not share a common baseline.

\textbf{A1 (baseline data residency, stated separately per comparison).} The read and aggregation comparisons rely on distinct assumptions regarding what data the cloud baseline already possesses; the assumptions for one comparison cannot be applied to the other.

\textit{A1a, read path.} This analysis assumes the cloud-only baseline retains a sufficiently recent copy of the edge-generated data to serve the query, and it does not account for the cost of maintaining that copy. In practice, maintaining this state requires either continuous replication or an ingestion delay, which implies A1a presents a favorable scenario for the cloud-only path. Consequently, the read comparison yields a conservative estimate for EA-DBMS.

\textit{A1b, aggregation path.} Here, the cloud-only baseline is assumed \textit{not} to hold the data for the current aggregation window; Equation~(\ref{eq:aggcloud}) therefore includes the cost of uploading this data at query time. This scenario defines the core comparison, as the alternative offered by EA-DBMS is precisely to avoid that upload. The comparison does not apply to a deployment that continuously ships raw telemetry irrespective of queries, as the transfer cost would already be incurred. Analyzing such a case would involve evaluating a synchronization policy rather than a query plan. Applying the upload charge while also assuming A1a would be inconsistent, which justifies treating the two scenarios separately.

\textbf{A2 (timing accounting).} The published DBMS-client durations used for $T_{\mathrm{local}}$ include the source systems' native metadata work. The model retains that work in $T_{\mathrm{local}}$ and defines $T_{\mathrm{cat}}$ as an \textit{additional PADEC-specific critical-path overhead}, such as policy and freshness validation, beyond the underlying execution-time input. Equations~(\ref{eq:readedge}) and~(\ref{eq:aggedge}) assume that these components do not duplicate work; the existence of native catalog access alone does not establish double-counting. The cited catalog-commit latencies are numerical proxies for this additional cost, not measurements of it, and the 1~ms lookup case remains an assumed design target.
If a future implementation or timing decomposition shows that an interval $\omega$ of a proposed catalog-cost input is already included in $T_{\mathrm{local}}$, that interval must be counted only once: replace the added cost by $T_{\mathrm{cat}}-\omega$, with $0\leq\omega\leq T_{\mathrm{cat}}$. Removing such duplicated work would increase the modeled read saving and the admissible bound on $T_{\mathrm{local}}$ by $\omega$; leaving it in would bias that comparison against edge execution. The present data do not quantify $\omega$, so the numerical evaluation retains the stated incremental-cost assumption without an overlap correction. This does not make a catalog-commit proxy an upper or lower bound on PADEC lookup cost.

\textbf{A3 (compression).} All size symbols represent bits transmitted on the wire; any applied compression is already factored into these values, so no compression factor is applied a second time. If the analysis were instead initiated from an uncompressed data volume $S_0$ and a uniform compression factor $\alpha \in (0,1]$ was applied to both paths, then $S = \alpha S_0$. In this scenario, the break-even threshold defined in Section~\ref{sec:aggpath}, expressed in transferred bits, would correspond to an uncompressed volume of $S^{*}/\alpha$. Consequently, while compression does not mathematically cancel out in a raw comparison, it does not systematically favor one path over the other. This explains why published compression ratios are not valid inputs for the parameter $\rho$.

\textbf{A4 (fixed compute).} The variables $T_{\mathrm{local}}$ and $T_{\mathrm{cloud}}$ are treated as constants while $S_{\mathrm{raw}}$ is varied. In practice, the computational cost for scanning and aggregation typically increases with input size. The high performance ratios observed at large payload sizes in Section~\ref{sec:aggpath} are thus an arithmetic outcome of this fixed-cost assumption. These results should not be interpreted as predictions of how performance scales with data volume.

\textbf{A5 (additivity).} The total latency for each path is modeled as the sum of independent components. This approach abstracts away contention, queueing delays, cache effects, serialization overhead, and variance.

\textbf{A6 (access link stands in for the edge node's cloud path).} No study reviewed here measures bandwidth or round-trip latency between an edge \textit{DBMS site} and a cloud region. The values assigned to $L^{\mathrm{tr}}_{ec}$, $B_{ec}$, and $B_{cd}$ are derived from measurements of client and access paths: specifically, from end-user devices to public edge sites, and from access-network vantage points to cloud datacenters. These values are representative of the modeled paths only under the deployment assumption that the edge node functions as an IoT gateway or micro-site, backhauled over the same cellular or access link---a common, though not universal, arrangement. A rack in a regional facility connected via fiber backhaul would exhibit different characteristics. Consequently, these three parameters ($L^{\mathrm{tr}}_{ec}$, $B_{ec}$, and $B_{cd}$) are labeled as \textsc{proxy} to reflect this limitation. This constitutes a measurement gap analogous to that for catalog lookup latency (Section~\ref{sec:sensitivity}). In contrast, $B_{ed}$ is \textit{not} among these proxy parameters: the source data reports client-measured downlink bandwidth \textit{from} edge-platform VMs \textit{to} clients, which corresponds directly to the edge-to-client direction required by the model, and is therefore labeled \textsc{direct}.

\textbf{A7 (common ingress for coordinated writes).} Equation (\ref{eq:c3}) applies to the globally coordinated path under both architectural configurations, assuming each permits the operation at an identical edge ingress prior to wide-area coordination and that $L_{dc}$ represents the same coordinator-to-coordinator round-trip latency in both cases. In a cloud-only deployment where the client writes directly to the cloud, the path would be a client-to-cloud access route and would not incur the edge-to-coordinator segment. Consequently, its C3 path would differ by $L^{\mathrm{inc}}_{ec} - L^{\mathrm{tr}}_{ec}$. No general sign is assumed for this difference. At baseline values, it equals $+6.8$ ms; however, these two quantities are distinct constructs with overlapping scenario ranges (3.6--26.8 ms and 8.45--100 ms), and $L^{\mathrm{tr}}_{ec}$ serves as a \textsc{proxy} measure, so the ordering is not established by the measurements used in this study. Thus, A7 states an equality adopted due to the absence of direct edge-to-coordinator measurements, not a bias with an established direction. Its numerical weight is reported in Section~\ref{sec:amdahl}.

\subsection{Write-Path Model}\label{sec:writepath}

For edge-local and asynchronously replicated writes (classes C0 and C1 from Section~\ref{sec:consistency}), the local commit path is defined as

\begin{equation}
T^{\mathrm{write}}_{\mathrm{local}} = L_{de} + T_{\mathrm{commit}},
\end{equation}
with synchronization deferred to

\begin{equation}
T_{\mathrm{sync}} = T_{\mathrm{batch}} + L^{\mathrm{tr}}_{ec} + \frac{S_{\mathrm{log}}}{B_{ec}} + T_{\mathrm{apply}}.
\end{equation}

For globally coordinated (C3) writes,

\begin{equation}\label{eq:c3}
T^{\mathrm{write}}_{\mathrm{global}} = L_{de} + L^{\mathrm{tr}}_{ec} + \kappa L_{dc} + T_{\mathrm{coord}},
\end{equation}

\noindent This model comprises four distinct segments rather than three. An operation first accesses the edge ingress ($L_{de}$). From there, it is transmitted to the initial regional or cloud coordinator ($L^{\mathrm{tr}}_{ec}$). Subsequently, the coordinators execute the protocol among themselves ($\kappa L_{dc}$), while $T_{\mathrm{coord}}$ represents the non-wide-area coordination overhead. The second segment is easy to omit, as $L_{dc}$ is defined strictly between datacenters and $T_{\mathrm{coord}}$ explicitly excludes wide-area operations; consequently, neither term accounts for this transmission. While this segment cancels out in the absolute difference between the two architectural models, it remains present in the denominator of the percentage-reduction calculation from Section~\ref{sec:amdahl}. This is the reason Section~\ref{sec:amdahl} details how the final result varies with its inclusion. Here, $\kappa$ denotes the number of wide-area message rounds mandated by the selected coordination protocol. Existing protocols differ materially in $\kappa$: parallel commits typically require a single inter-datacenter round trip in the common case \cite{taft2020cockroachdb}, decentralized co-coordinators necessitate two, and a two-phase commit protocol layered over Paxos demands three \cite{zhang2024fast}. Under assumption A7 outlined in Section~\ref{sec:querypath}, Equation~(\ref{eq:c3}) yields identical results for both an EA-DBMS and a cloud-only architecture, since edge autonomy provides no benefit to an operation that must contact a remote quorum.

\subsection{Model Parameterization}\label{sec:params}

Table~\ref{tab:params} lists the model parameters, while Table~\ref{tab:paired} provides the paired latency measurements used to establish $L^{\mathrm{inc}}_{ec}$.

Each row in Table~\ref{tab:params} provides an operational definition, the value employed, and a designated \textit{construct match}: \textsc{direct} indicates that the cited study measures the precise quantity the model requires, \textsc{proxy} denotes measurement of a related but distinct quantity, and \textsc{assumed} applies when no cited study supplies the value at all. The two non-\textsc{direct} classifications capture distinct circumstances; their distinction lies in \textit{how evidence enters the model}, not in whether any citation exists. A \textsc{proxy} parameter employs cited measurements of an associated construct as numerical substitutes, or selects a baseline from a scenario range established using such substitutes; in both cases, the cited quantities do not measure the construct the model needs. Parameters $B_{ec}$, $B_{cd}$, and $T_{\mathrm{cat}}$ derive their baselines from cited numbers corresponding to an incorrect construct. Conversely, the 20~ms baseline for $L^{\mathrm{tr}}_{ec}$ represents a selection made within a range informed by those numbers. An \textsc{assumed} parameter adopts a value or range chosen by the authors, which no cited study supplies for the construct the model needs; where citations accompany such a parameter, as with $T_{\mathrm{cloud}}$, they serve as contextual anchors delineating the range rather than the source of the value. Precisely half of the parameters are non-\textsc{direct}, distributed equally across the two categories.

Within the set of sixteen parameters, eight are classified as \textsc{direct} ($L_{de}$, $L^{\mathrm{inc}}_{ec}$, $B_{ed}$, $T_{\mathrm{local}}$, $\rho$, $\kappa$, $L_{dc}$, $T_{\mathrm{coord}}$), while four are considered \textsc{proxy} ($L^{\mathrm{tr}}_{ec}$, $B_{ec}$, $B_{cd}$, $T_{\mathrm{cat}}$) and the remaining four are designated as \textsc{assumed} ($T_{\mathrm{cloud}}$, $T_{\mathrm{merge}}$, $S_{\mathrm{result}}$, $S_{\mathrm{raw}}$). This consistent parameter inventory is applied throughout Sections~\ref{sec:sensitivity}, \ref{sec:threats} and~\ref{sec:limitations}. Four of the seven quantities in the read-path expression are not \textsc{direct}. Section~\ref{sec:sensitivity} demonstrates that the two broadest scenario spans for non-\textsc{direct} quantities correspond to two of them, although the second-widest span overall is attributed to the \textsc{direct} parameter $T_{\mathrm{local}}$. The two downlink parameters share a common assigned value and source but not a construct match; consequently, they are listed in separate rows.

The Xu et al.~\cite{xu2021edge} pairs are based on the network results in Section~3.1 and Figure~2(a) of the cited IMC paper (printed p.~41): the 5G edge value is 10.4~ms there, although the introductory findings list 11.7~ms. The 5G cloud value in Table~\ref{tab:paired} is the rounded value implied by the reported $1.35\times$ ratio; the LTE cloud value is likewise obtained from the reported $1.42\times$ ratio. These are paired-study inputs with limited reporting precision, not additional measurements.

Two consequences follow from applying this discipline. First, wide-area latency comprises two distinct constructs. $L^{\mathrm{inc}}_{ec}$ is defined as an increment between a client's edge path and its cloud path, meaning it can only be derived from studies that measure both from identical vantage points; Table~\ref{tab:paired} lists the four such paired increments available. In contrast, $L^{\mathrm{tr}}_{ec}$ represents the transport round-trip time for a payload traveling from an edge site to a cloud region. Country-level reachability bands \cite{corneo2021clouds} and distance-regression intercepts \cite{ingabire2024clearing} \textit{inform its proxy scenario range} without measuring it, as they observe client and access paths to the cloud rather than edge-site paths directly. This is why $L^{\mathrm{tr}}_{ec}$ is labeled \textsc{proxy} under assumption A6. Because these sources do not measure an increment, they are never used to assign a value to $L^{\mathrm{inc}}_{ec}$. Second, the model requires the incremental critical-path overhead of a PADEC metadata lookup under A2. TreeCat reports catalog-read measurements as well as commit measurements, but its file-metadata retrieval workload does not directly measure this overhead \cite{oh2025treecat}. The 10 ms value used here is a commit-based proxy; Section~\ref{sec:readpath} also evaluates an assumed 1 ms lookup target.

\begin{table}[!htbp]
\centering\small
\footnotesize\setlength{\tabcolsep}{3pt}
\caption{Model parameters. \textsc{direct} = the cited study measures this construct; \textsc{proxy} = it measures a related construct; \textsc{assumed} = the value is selected for the model and no cited study supplies it, any citation shown being a contextual anchor for the range. No entry is a measurement of EA-DBMS itself. A baseline lying strictly inside a range is a choice by the authors, not a measurement.}\label{tab:params}

\begin{tabularx}{\textwidth}{LLL>{\raggedright\arraybackslash}m{9.2cm}L}
\toprule
\textbf{Param.} & \textbf{Baseline} & \textbf{Match} & \textbf{Operational Definition and Range} & \textbf{Source} \\
\midrule
$L_{de}$ & 10.5 ms & \textsc{direct} & Client-to-nearest-edge-site RTT; 10.4--34.2 ms across 5G, Wi-Fi and LTE & \cite{xu2021edge} \\[2.5pt]
$L^{\mathrm{inc}}_{ec}$ & 26.8 ms & \textsc{direct} & Paired client-side increment: client-to-cloud minus client-to-edge RTT; 3.6--26.8 ms over Table~\ref{tab:paired}. Baseline is the largest, i.e.,\ most favorable. Read path only & \cite{xu2021edge,fezeu2023mmwave} \\[2.5pt]
$L^{\mathrm{tr}}_{ec}$ & 20 ms & \textsc{proxy} & Edge-site-to-cloud transport RTT; aggregation, synchronization, C3 ingress. Unmeasured path; the 8.45--100 ms range is informed by a fitted regression \textit{intercept} and minimum-RTT bands, both client-to-cloud. A6 & \cite{ingabire2024clearing,corneo2021clouds} \\[2.5pt]
$B_{ec}$ & 52 Mbps & \textsc{proxy} & Edge-site-to-cloud uplink; 5.41--130 Mbps, MQTT goodput to iperf3 maximum. Measured on a cellular \textit{access} link from devices; stands for the edge node's cloud path only under A6 & \cite{xu2021edge,pipan2026performance} \\[2.5pt]
$B_{ed}$ & 497 Mbps & \textsc{direct} & Edge-to-client downlink carrying the result; iperf3 downlink measured by clients in 25 cities \textit{from edge-platform VMs}---this construct and direction. The 100--497 Mbps span is an assumed scenario & \cite{xu2021edge} \\[2.5pt]
$B_{cd}$ & 497 Mbps & \textsc{proxy} & Cloud-to-client downlink; unmeasured, so the $B_{ed}$ figure stands in under A6. Equal to $B_{ed}$ at baseline, so the result term cancels. Same assumed 100--497 Mbps scenario span as $B_{ed}$ & \cite{xu2021edge} \\[2.5pt]
$T_{\mathrm{local}}$ & 40 ms & \textsc{direct} & Edge-side execution of a simple aggregation; 15--81 ms on a Raspberry Pi 4 across four DBMSs, $\approx$100 ms for a $10^7$-point IoTDB aggregation. A2 & \cite{grzesik2020comparative,wang2023iotdb} \\[2.5pt]
$T_{\mathrm{cloud}}$ & 5 ms & \textsc{assumed} & Remote execution of the same query. Scenario range 1.3--73 ms, bracketing a datacenter read-only transaction and an in-browser engine---not interchangeable systems & \cite{corbett2012spanner,kohn2022duckdbwasm} \\[2.5pt]
$T_{\mathrm{cat}}$ & 10 ms & \textsc{proxy} & Incremental PADEC-specific critical-path overhead, A2. Catalog \textit{commit} latencies (10 ms TreeCat, 250 ms Iceberg, 1500 ms Delta Lake) are proxies, not measurements of this overhead. A 1 ms lookup target is also evaluated & \cite{oh2025treecat} \\[2.5pt]
$\rho$ & 0.189 & \textsc{direct} & Transmitted-to-raw volume after \textit{local reduction}; 0.189--0.980 on-edge aggregation of vehicle telemetry, 0.018--0.027 anomaly-only. Compression excluded, A3 & \cite{grzesik2022onedge,karadas2026anomaly} \\[2.5pt]
$\kappa$ & 2 & \textsc{direct} & Wide-area rounds per coordinated commit; 1 with parallel commits, 2 with decentralized co-coordinators, 3 for two-phase commit over Paxos & \cite{taft2020cockroachdb,zhang2024fast} \\[2.5pt]
$L_{dc}$ & 98 ms & \textsc{direct} & Inter-datacenter RTT; 29--240 ms measured matrix, 98 ms Frankfurt--Virginia & \cite{zhang2024fast} \\[2.5pt]
$T_{\mathrm{coord}}$ & 14.4 ms & \textsc{direct} & Non-wide-area coordination work; inter-zone distance below 1 ms, decomposed into $\approx$5 ms commit wait and $\approx$9 ms Paxos, so additive with $\kappa L_{dc}$ & \cite{corbett2012spanner} \\[2.5pt]
$T_{\mathrm{merge}}$ & 5 ms & \textsc{assumed} & Regional merge of partial results & --- \\[2.5pt]
$S_{\mathrm{result}}$ & 10 kB & \textsc{assumed} & Final result payload; unmeasured for edge DBMS workloads. Evaluation range 10 kB--1 MB: a dashboard tile at the low end, and at the high end the bulk transfer Section~\ref{sec:aggpath} covers & --- \\[2.5pt]
$S_{\mathrm{raw}}$ & swept & \textsc{assumed} & Raw payload per aggregation window; the independent variable of Section~\ref{sec:aggpath}, whose threshold $S^{*}$ solves for it. The finite-volume latency ratios are evaluated at 1 MB and 100 MB & --- \\
\bottomrule
\end{tabularx}

\end{table}

\begin{table}[!htbp]
\centering\small
\caption{The four construct-matched paired measurements of the client-side latency increment $L^{\mathrm{inc}}_{ec}$, and the resulting upper bound on edge-local execution time from Equation~(\ref{eq:threshold}), at the proxy catalog cost (10 ms) and at the assumed in-process design target (1 ms). Published DBMS execution times on a Raspberry Pi 4 span 15--81 ms \cite{grzesik2020comparative}, so a threshold below 15 ms leaves no winning execution time in that range under the model.}\label{tab:paired}

\begin{tabularx}{\textwidth}{Llll}
\toprule
\textbf{Paired Measurement} & \boldmath{$L^{\mathrm{inc}}_{ec}$} & \textbf{Bound on \boldmath{$T_{\mathrm{local}}$}, \boldmath{$T_{\mathrm{cat}}=10$} ms} & \textbf{Bound, \boldmath{$T_{\mathrm{cat}}=1$} ms} \\
\midrule
5G, nearest edge vs.\ nearest cloud \cite{xu2021edge} & 3.6 ms & $-1.4$ ms (no edge node wins) & 7.6 ms (none wins) \\
Wi-Fi, nearest edge vs.\ nearest cloud \cite{xu2021edge} & 9.3 ms & 4.3 ms (none wins) & 13.3 ms (none wins) \\
LTE, nearest edge vs.\ nearest cloud \cite{xu2021edge} & 14.4 ms & 9.4 ms (none wins) & 18.4 ms (fast node wins) \\
Commercial 5G, MEC site vs.\ cloud region \cite{fezeu2023mmwave} & 26.8 ms & 21.8 ms (fast node wins) & 30.8 ms (fast node wins) \\
\bottomrule
\end{tabularx}

\end{table}

\FloatBarrier
\section{Proposed EA-DBMS Architecture}\label{sec:architecture}

\subsection{Architectural Overview}

\begin{figure}[!htbp]
\centering
\begin{tikzpicture}[
  font=\small,
  node distance=0.95cm,
  tier/.style={draw, rounded corners=3pt, align=center, text width=0.80\textwidth, inner sep=7pt},
  flow/.style={<->, >=Stealth, thick},
  flabel/.style={font=\scriptsize\itshape, fill=white, inner sep=2pt, align=center}
]
\node[tier, fill=black!14] (cloud) {\textbf{Cloud tier}\\[2pt]
  global catalog \;\textbullet\; policy registry \;\textbullet\; long-term storage \;\textbullet\; historical analytics};
\node[tier, fill=black!9, below=of cloud] (regional) {\textbf{Regional tier}\\[2pt]
  regional catalog view \;\textbullet\; cross-edge aggregation \;\textbullet\; intra-domain coordination};
\node[tier, fill=black!4, below=of regional] (edge) {\textbf{Edge tier}\\[2pt]
  local catalog cache \;\textbullet\; storage engine \;\textbullet\; query executor \;\textbullet\; transaction manager \;\textbullet\; recovery manager};
\node[tier, below=of edge] (device) {\textbf{Device tier}\\[2pt]
  sensors \;\textbullet\; controllers \;\textbullet\; mobile clients \;\textbullet\; optional buffers};
\draw[flow] (cloud) -- (regional) node[midway, flabel] {metadata \,\textbullet\, synchronization logs \,\textbullet\, global query fragments};
\draw[flow] (regional) -- (edge) node[midway, flabel] {partial results \,\textbullet\, catalog epochs \,\textbullet\, log ranges};
\draw[flow] (edge) -- (device) node[midway, flabel] {measurements \,\textbullet\, local reads and writes};
\draw[decorate, decoration={brace, amplitude=6pt}, thick]
  ([xshift=-6pt]edge.south west) -- ([xshift=-6pt]cloud.north west)
  node[midway, xshift=-14pt, rotate=90, anchor=south, font=\scriptsize] {PADEC: distributed catalog};
\end{tikzpicture}
\caption{Conceptual EA-DBMS deployment model. The edge tier contains the DBMS components required for local execution, metadata lookup, transaction admission, logging, synchronization, and recovery; PADEC spans the cloud, regional, and edge tiers as a distributed, versioned catalog.}\label{fig:architecture}
\end{figure}
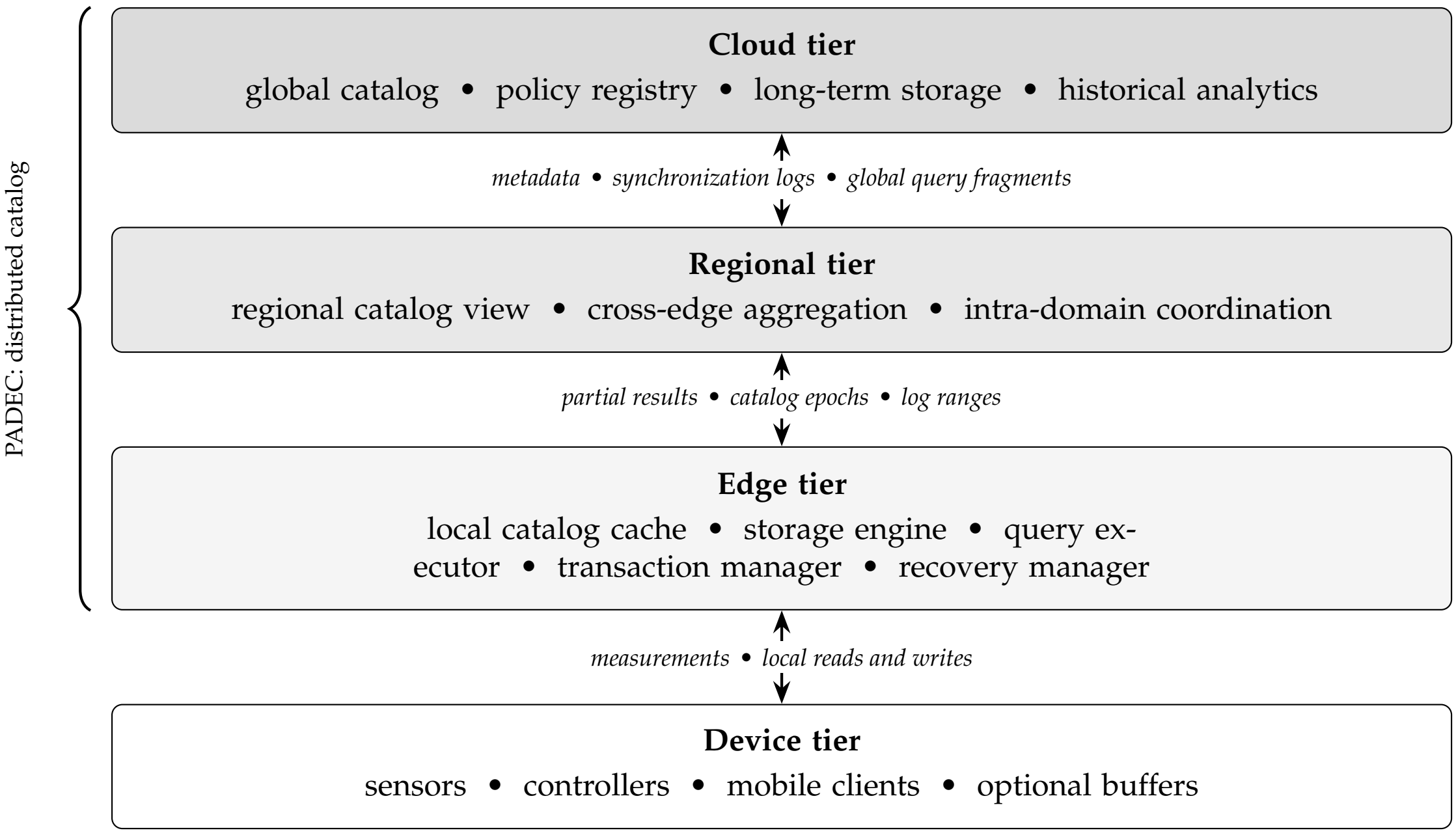

EA-DBMS adopts a distributed database architecture that incorporates the edge as a first-class execution tier. This design comprises seven fundamental components. An \textit{edge-local storage engine} offers durable, indexed local storage, supporting write-ahead logging and checkpointing. The architecture does not prescribe a specific physical engine, requiring only that its resource costs and capacities be registered within the catalog. A \textit{distributed catalog and metadata manager} (PADEC, Section~\ref{sec:padec}) maintains the metadata defined in Equation~(\ref{eq:meta}), utilizing a local cache and versioned epochs. A \textit{local query executor} and a \textit{hierarchical query planner} are responsible for query execution and placement decisions, while a \textit{transaction and consistency manager} classifies operations and controls their admission. A \textit{replication and synchronization manager} handles log shipment and application. The final component, a \textit{recovery, observability, and governance layer}, performs local recovery and node reintegration, enforces privacy and data retention policies, and exports the performance metrics detailed in Appendix~\ref{sec:bench}---including catalog access latency, synchronization delay, conflict rate, staleness, and reintegration time. These metrics are consumed by both the planner's cost model and the system operator. The conceptual deployment model is illustrated in Figure~\ref{fig:architecture}.

A defining architectural choice is that the edge tier functions as an active execution platform rather than a simple cache. It supports a full database management system environment, which handles local metadata lookups, query execution, transaction admission, logging, synchronization, and recovery procedures.

\subsection{PADEC: Policy-Aware Distributed Edge Catalog}\label{sec:padec}

PADEC serves as the core mechanism for EA-DBMS. While a conventional database catalog informs the optimizer about data content, the EA-DBMS catalog extends this role. It also specifies data location, recency, ownership, potential mobility, applicable consistency contracts, and which execution tiers are both technically and legally permitted to process the data.

The PADEC structure can be formally represented as a tuple.

\begin{equation}
\mathit{PADEC} = \langle M_S,\ M_P,\ M_R,\ M_F,\ M_C,\ M_G,\ M_\Xi,\ M_V \rangle,
\end{equation}

Its constituent components are detailed in Table~\ref{tab:padec}.

\begin{table}[!htbp]
\centering\small
\caption{PADEC metadata dimensions.}\label{tab:padec}

\begin{tabularx}{\textwidth}{llL}
\toprule
\textbf{Component} & \textbf{Dimension} & \textbf{Role} \\
\midrule
$M_S$ & Schema metadata & Tables, attributes, constraints, indexes, views, schema versions \\
$M_P$, $M_R$ & Partition and replica metadata & Partition key, owner site, replica set, retention policy, migration eligibility, synchronization state \\
$M_F$ & Freshness metadata & Last synchronization epoch, staleness bound, replica validity \\
$M_C$ & Consistency metadata & Local commit, asynchronous replication, bounded staleness, or global coordination \\
$M_G$ & Governance metadata & Privacy label, access-control rule, audit requirement, allowed execution domains, conflict handlers \\
$M_\Xi$ & Resource metadata & CPU, memory, storage, bandwidth, queue length, energy budget if available \\
$M_V$ & Recovery metadata & Catalog epoch, log range, checkpoint version, reintegration status \\
\bottomrule
\end{tabularx}

\end{table}

\textit{Epoch model.} Only the catalog coordinator issues epochs, in strictly increasing order. An edge site's epoch therefore cannot exceed the coordinator's current epoch. Disconnected sites cannot introduce schema or policy changes; they install coordinator-issued changes during reintegration. This restriction permits a one-directional catalog merge without catalog-level conflict resolution. It does not imply a stable coordinator epoch: the reintegration algorithm of Section~\ref{sec:algorithms} checks the target epoch atomically when granting global eligibility.

A query plan remains valid only when it satisfies the PADEC constraints. Query optimization within the EA-DBMS therefore constitutes a dual problem of minimizing execution cost while ensuring metadata validity. Since the catalog is accessed during the query critical path, its access cost, $T_{\mathrm{cat}}$, becomes a component of the latency model detailed in Section~\ref{sec:querypath}. As demonstrated in Section~\ref{sec:readpath}, the sign of the read-path result depends on this catalog cost, a dependency that motivates the implementation of a local catalog cache at the edge tier.

\subsection{Data Placement Model}

For every partition $P_i \in D$, an associated metadata record $M(P_i)$, as defined in Equation~(\ref{eq:meta}), is maintained. This record is extended with retention policy details and optimizer statistics. The designated \textit{owner} site is responsible for processing primary writes according to the default policy. \textit{Replica} sites hold synchronized copies, cached subsets, or data summaries. Catalog compatibility is governed by the schema version, while the required level of coordination for read and write operations---whether local, regional, or global---is determined by the consistency class. This model accommodates data owned by edge nodes as well as reference data managed in the cloud.

\subsection{Local Query Executor}

The local query executor handles queries directly on edge-resident data, supporting operations such as point lookups, range scans, local filtering, projection, and local aggregation. It also executes local joins on relations available at the edge, processes time-window queries, and generates partial results for hierarchical aggregation. Its implementation is workload-dependent and may utilize a relational engine, a time-series engine, an embedded analytical engine, or a pluggable storage engine, as the architecture does not prescribe a specific engine. A core requirement at the DBMS level is that the catalog and optimizer have visibility into local execution.

\subsection{Hierarchical Query Planner}

The hierarchical query planner decomposes a given query $Q$ into a set of subplans.

\begin{equation}
Q \rightarrow \{q_{e_1}, q_{e_2}, \ldots, q_{e_k}, q_r, q_c\},
\end{equation}

These subplans include $q_{e_i}$ for execution at edge site $e_i$, $q_r$ for a regional site, and $q_c$ for the cloud if necessary. The planner's objective is to minimize the total cost.

\begin{equation}\label{eq:cost}
\mathit{Cost}(Q) = \sum_i \mathit{Cost}_{\mathrm{exec}}(q_i, n_i) + \sum_{i,j} \mathit{Cost}_{\mathrm{transfer}}(d_{i,j}) + \mathit{Cost}_{\mathrm{coord}} + \mathit{Penalty}_{\mathrm{policy}},
\end{equation}

In this formulation, $d_{i,j}$ represents the volume of data transferred between subplans. The associated transfer cost is a function of bandwidth, latency, serialization overhead, compression, and final result size. Policy-based penalties are applied to exclude invalid plans, such as those that would transfer privacy-restricted raw data to the cloud. The planner is designed to support the four execution modes defined in Table~\ref{tab:modes}.

\begin{table}[!htbp]
\centering\small
\caption{Execution modes in the hierarchical query planner.}\label{tab:modes}

\begin{tabularx}{\textwidth}{lL}
\toprule
\textbf{Mode} & \textbf{Description} \\
\midrule
Local-only & Query is answered entirely at one edge site. \\
Edge-partitioned & Query is split across multiple edge sites and merged regionally or in the cloud. \\
Edge--cloud hybrid & Operators run partly at the edge and partly in the cloud. \\
Cloud-only fallback & Query runs in the cloud when data, policy, or resource constraints require it. \\
\bottomrule
\end{tabularx}

\end{table}

\subsection{Planning, Routing, and Reintegration Algorithms}\label{sec:algorithms}

Algorithm~\ref{alg:plan} has three phases: exact policy filtering, exact placement for the tractable subclasses in Section~\ref{sec:complexity} or placement on a relaxation, and heuristic capacity repair when needed. Unlike the decision problem in Definition~\ref{def:pcop}, this procedure seeks a low-cost placement satisfying the policy and capacity constraints and therefore takes no bound $B$: evaluating a returned placement on the original graph and obtaining a cost at most $B$ certifies a yes-instance, whereas a cost above $B$ in a heuristic branch, or $\bot^{\mathrm{heur}}$, does not certify a no-instance. An exact branch can decide the bound by comparing its optimum with $B$; $\bot^{\mathrm{inf}}$ certifies infeasibility independently of $B$.
Here, $\mathit{admissible}(\mathit{req}(Q))$ denotes the consistency classes that meet the contract requested by $Q$; no total ordering is assumed among the classes in Table~\ref{tab:consistency}. For the repair phase, define the scalar priority as

\begin{equation}\label{eq:priority}
\mathit{pri}_n(o) \;=\; \max_{j \,\in\, \mathit{ovl}(n)} \frac{r(o)_j}{D_n(j)},
\qquad D_n(j) = \sum_{o' \,:\, \pi(o')=n} r(o')_j ,
\end{equation}

\noindent where $\mathit{ovl}(n) = \{ j : D_n(j) > R(n)_j \}$ contains the overloaded resource dimensions. Normalization by $D_n(j)$ is well-defined even for zero capacity because $D_n(j) > R(n)_j \ge 0$ on these dimensions.
Let $C_G(\pi)$ denote the left-hand side of Equation~(\ref{eq:pcop-cost}) on the original directed graph $G$, and let $\pi^{o\to n'}$ differ from the current placement $\pi$ only by assigning $o$ to $n'$ instead of $n=\pi(o)$. The move cost is
\begin{equation}\label{eq:delta-cost}
\begin{aligned}
\Delta\mathit{Cost}_{\pi}(o,n\to n')
&=C_G(\pi^{o\to n'})-C_G(\pi)\\
&=w(o,n')-w(o,n)\\
&\quad+\sum_{x\in O\setminus\{o\}}d(o,x)\big[c(n',\pi(x))-c(n,\pi(x))\big]\\
&\quad+\sum_{x\in O\setminus\{o\}}d(x,o)\big[c(\pi(x),n')-c(\pi(x),n)\big].
\end{aligned}
\end{equation}
Both incoming and outgoing edges contribute, each at its own directional coefficient; self-edges contribute zero because $c(n,n)=0$. Equation~(\ref{eq:delta-cost}) always uses the original graph, including edges omitted by the Phase~2 forest relaxation, and is recomputed for the current placement after each move. A negative value reduces the objective, but repair may require a positive-cost move. The priority, candidate-capacity checks, and move costs all use the current demands $D_n$; ties can be broken by a fixed operator/site ordering.

For the final Phase~2 branch, construct the undirected simple graph $\widetilde{G}=(O,\widetilde{E})$: distinct operators $o,o'$ share an edge if $G$ contains a dataflow edge in either direction. Following Definition~\ref{def:pcop}, absent directions have volume zero. Assign each unordered pair the weight
\begin{equation}\label{eq:omega}
\widetilde{\omega}(\{o,o'\}) = \max_{n \in A(o),\; n' \in A(o')} \big[\, d(o,o')\,c(n,n') + d(o',o)\,c(n',n) \,\big].
\end{equation}
The directional contributions are summed before maximizing over site pairs. Thus the weight is invariant under exchanging the endpoint labels even when $c$ is asymmetric. The bracketed expression is the pair cost $\delta$ used by the tree dynamic program in Proposition~\ref{prop:tree}.

$\Call{MaxWeightSpanningForest}{\cdot}$ selects an acyclic set of operator pairs with maximum total retained weight. A retained pair keeps both directional volumes for the subsequent dynamic program; the undirected representation imposes no orientation on the dataflow. The selection respects the acyclicity constraint and therefore need not discard the globally lightest pairs. This is an initialization heuristic for the original objective: optimizing the retained forest does not establish optimality on $G$, and Phase~3 evaluates every move on $G$ using Equation~(\ref{eq:delta-cost}).

The two failure modes in Algorithm~\ref{alg:plan} have different meanings. An empty admissible set or an overloaded forced single-site placement proves infeasibility and returns $\bot^{\mathrm{inf}}$. Failure to find an allowed repair move returns $\bot^{\mathrm{heur}}$, which proves neither infeasibility nor optimality.

The explicit visited-site sets ensure termination: each move adds a previously unvisited admissible site to one $V(o)$, so at most $\sum_{o\in O}(|A(o)|-1)\le k(|N|-1)$ moves are possible, followed by at most one iteration returning $\bot^{\mathrm{heur}}$. This bound does not require the cost to decrease. Candidate destinations remain in the fixed sets $A(o)$, preserving the snapshot-relative policy and freshness constraints. The general branch is a heuristic and may fail on a feasible instance; Theorem~\ref{thm:feas} rules out a polynomial-time complete feasibility solver unless $\mathrm{P}=\mathrm{NP}$.

\begin{algorithm}[!htbp]
\small
\caption{Policy-filtered hierarchical planning.}\label{alg:plan}
\begin{algorithmic}[1]
\Require query $Q$; catalog snapshot $M$; site set $N$; capacities $R(\cdot)$
\Ensure a policy-valid, capacity-feasible placement $\pi$; or $\bot^{\mathrm{inf}}$, which proves that no such placement exists; or $\bot^{\mathrm{heur}}$, which means only that the repair heuristic failed
\State $G=(O,E) \gets \Call{LogicalPlan}{Q}$ \Comment{$|O| = k$}
\ForAll{$o \in O$} \Comment{Phase 1: policy filter, $O(k|N|)$, exact}
  \State $A(o) \gets \{\, n \in N \;:\; \mathit{domain}(n) \in \mathit{allowed}(\mathit{label}(o)) \,\}$
  \State $A(o) \gets A(o) \cap \{\, n : \mathit{staleness}(n,o) \le \mathit{Bound}(Q) \,\} \cap \{\, n : \mathit{class}(n,o) \in \mathit{admissible}(\mathit{req}(Q)) \,\}$
  \If{$A(o) = \emptyset$} \State \Return $\bot^{\mathrm{inf}}$ \EndIf
\EndFor
\State $\mathit{slack} \gets \big[\;R(n) \ge \sum_{o \in O} r(o) \ \ \forall n \in N \;\big]$ \Comment{Phase 2: placement}
\If{$\bigcup_{o} A(o) = \{n_0\}$ for a single site $n_0$} \Comment{placement is forced}
  \State $\pi \gets \{\, o \mapsto n_0 : o \in O \,\}$
  \If{$\sum_{o \in O} r(o) \le R(n_0)$ componentwise} \State \Return $\pi$ \Comment{exact}
  \Else\ \State \Return $\bot^{\mathrm{inf}}$ \Comment{proves infeasibility: no other site is admissible}
  \EndIf
\ElsIf{$\mathit{slack}$ \textbf{and} the undirected graph underlying $G$ is a forest}
  \State $\pi \gets \Call{TreeDP}{G, A}$;\quad \Return $\pi$ \Comment{exact, $O(k|N|^2)$, Proposition~\ref{prop:tree}}
\ElsIf{$\mathit{slack}$ \textbf{and} $|\bigcup_{o} A(o)| = 2$}
  \State $\pi \gets \Call{MinCutPlacement}{G, A}$;\quad \Return $\pi$ \Comment{exact, Proposition~\ref{prop:twosite}}
\ElsIf{ undirected graph underlying $G$ is a forest}
  \State $\pi \gets \Call{TreeDP}{G, A}$ \Comment{capacity-relaxed: exact for (\ref{eq:pcop-cost}), ignores (\ref{eq:pcop-cap})}
\Else
  \State $\widetilde{G} \gets \Call{Undirected}{G}$ \Comment{one undirected edge per operator pair, weight (\ref{eq:omega})}
  \Statex \hspace{\algorithmicindent}\Comment{both directions charged at their own $c$, which need not be symmetric}
  \State $G' \gets \Call{MaxWeightSpanningForest}{\widetilde{G}, \widetilde{\omega}}$ \Comment{relaxation: max retained weight, acyclic}
  \State $\pi \gets \Call{TreeDP}{G', A}$
\EndIf
\State $V(o)\gets\{\pi(o)\}$ for every $o\in O$ \Comment{sites visited after Phase 2}
\State $D_n\gets\sum_{o:\pi(o)=n}r(o)$ for every $n\in N$
\While{$\exists\, n \in N$ with $D_n \not\le R(n)$} \Comment{Phase 3: capacity repair, heuristic}
  \State $n \gets$ any such site, chosen by largest $\max_j (D_n(j) - R(n)_j)$ \Comment{most overloaded first}
  \State $o^{\star} \gets \arg\max_{o : \pi(o)=n} \mathit{pri}_n(o)$ \Comment{Equation~(\ref{eq:priority})}
  \State $\mathcal{C} \gets \{\, n'' \in A(o^{\star})\setminus V(o^{\star}) : D_{n''}+r(o^{\star})\le R(n'')\text{ componentwise}\,\}$
  \If{$\mathcal{C} = \emptyset$} \State \Return $\bot^{\mathrm{heur}}$ \EndIf
  \State $n^{\star} \gets \arg\min_{n'' \in \mathcal{C}} \Delta \mathit{Cost}_{\pi}(o^{\star}, n \rightarrow n'')$ \Comment{Equation~(\ref{eq:delta-cost})}
  \State $\pi(o^{\star}) \gets n^{\star}$; \quad $V(o^{\star})\gets V(o^{\star})\cup\{n^{\star}\}$
  \State $D_n\gets D_n-r(o^{\star})$; \quad $D_{n^{\star}}\gets D_{n^{\star}}+r(o^{\star})$
\EndWhile
\State \Return $\pi$
\end{algorithmic}
\end{algorithm}

Read operations that permit bounded staleness, corresponding to class C2, are handled by Algorithm~\ref{alg:route}. This routine specifies routing against the freshness dimension $M_F$. The reference must be valid for the requested contract: a previously verified snapshot is sufficient only when that snapshot is explicitly accepted. A request for freshness relative to the current coordinator epoch requires an authoritative check; if it cannot be obtained during disconnection, the request is unavailable. Escalation retries with the owner under the same policy, freshness, and consistency checks and returns unavailability if they cannot be satisfied; it never relaxes the contract.

\begin{algorithm}[!htbp]
\small
\caption{Freshness-bounded read routing.}\label{alg:route}
\begin{algorithmic}[1]
\Require partition $P$; epoch-lag bound $\beta$; requested contract $\mathit{req}$; verified reference epoch $e_{\mathrm{ref}}$, or $\bot$ if unavailable
\Ensure a site satisfying the snapshot-relative contract, or contract unavailability
\If{$e_{\mathrm{ref}} = \bot$} \State \Return \Call{ContractUnavailable}{} \EndIf
\State $\mathcal{R} \gets \mathit{replicas}(P) \cup \{\mathit{owner}(P)\}$
\State $\mathcal{C} \gets \{\, n \in \mathcal{R} \;:\; 0 \le e_{\mathrm{ref}} - \mathit{syncEpoch}(n,P) \le \beta \ \wedge\ \mathit{class}(n,P) \in \mathit{admissible}(\mathit{req}) \ \wedge\ \mathit{policyOK}(n,P) \,\}$
\If{$\mathcal{C} = \emptyset$} \State \Return \Call{EscalateOrFail}{$\mathit{owner}(P),\mathit{req},\beta,e_{\mathrm{ref}}$}
\EndIf
\State \Return $\arg\min_{n \in \mathcal{C}} \widehat{T}(n)$ \Comment{$\widehat{T}$: estimated response time from the cost model}
\end{algorithmic}
\end{algorithm}

Algorithm~\ref{alg:reint} specifies reintegration after disconnection and operationalizes hypothesis H5. Each invocation targets the coordinator epoch $v_g$ read at its start; the coordinator may advance while synchronization is in progress. Eligibility is therefore granted by an atomic coordinator operation, $\Call{MarkEligibleIfEpoch}{e,v_g}$, that compares the current epoch with $v_g$ and marks the site eligible only if they match. A separate epoch read followed by an unconditional mark would leave a race.

Catalog application durably records the installed local epoch. Synchronization requests and incoming batches carry $v_g$ and are validated against that epoch; a stale-epoch rejection aborts the pass before the eligibility step. Timeouts and failed state updates stop the pass. If the reply to the final conditional mark is lost, its durable coordinator status must be resolved before retry or participation in a global plan; the site assumes no local eligibility from a timeout. Persistent acknowledgments, quarantine records, and the watermark are retained for retry against a newly obtained epoch. Retries are separate invocations: the algorithm does not spin until the coordinator stops advancing.

The conditional mark is serialized with coordinator epoch advancement. Its eligibility record is tagged with $v_g$, and a subsequent advance invalidates that record for new global-plan admission until revalidation. One reintegration invocation runs per site; the final local validation and conditional mark are serialized with local state changes that could invalidate the guard. These requirements make the guard and epoch check refer to the same validated state. They do not assume that the coordinator epoch remains stable throughout reintegration. If the epoch advances after a successful mark, the tagged record prevents that success from authorizing plans under the newer epoch.

Acknowledgment is an explicit persistent state. Positions confirmed durable and stored in $\mathit{Ack}_e$ are excluded from later transmission. If the coordinator persists a record but its acknowledgment is lost before the site records it, a retry may retransmit that record; the receiver must deduplicate such retries by stable site/record identifiers. Thus the non-retransmission guarantee concerns acknowledgments known durably at the site, not exactly-once network delivery.

\begin{algorithm}[!htbp]
\small
\caption{Reintegration of a reconnecting edge site $e$.}\label{alg:reint}
\begin{algorithmic}[1]
\Require persistent state: epoch $v_e$; log $\mathit{WAL}_e$; acknowledged watermark $a_e$; quarantined records $Z_e$; out-of-order acknowledged positions $\mathit{Ack}_e$. $\mathit{pos}(\cdot)$ maps records to positions
\Ensure a completed pass applies non-conflicting incoming updates and compacts only safe records; global eligibility requires an atomic epoch match
\State \Call{MarkReintegrating}{$e$} \Comment{exclude $e$ from global plans}
\State $v_g \gets \Call{GetEpoch}{\mathit{coordinator}}$
\State \textbf{assert} $v_e \le v_g$ \Comment{coordinator-issued epochs}
\If{$v_e < v_g$} \State \Call{ApplyCatalogDelta}{$e,v_e,v_g$} \Comment{durably update catalog and $v_e$}
\EndIf
\State $\mathit{Pending} \gets \{\, u \in \mathit{WAL}_e : \mathit{pos}(u) > a_e \ \wedge\ \mathit{pos}(u) \notin \mathit{Ack}_e \,\}$
\State $(U_{\mathrm{send}}, Z_e) \gets \Call{PolicyFilter}{\mathit{Pending} \cup Z_e,v_g}$
\State $\mathit{Ack} \gets \Call{Send}{U_{\mathrm{send}},v_g}$ \Comment{positions confirmed durable}
\State $\mathit{Ack}_e \gets \mathit{Ack}_e \cup \mathit{Ack}$ \Comment{persist before continuing}
\State $U_{\mathrm{in}} \gets \Call{Receive}{v_g}$ \Comment{epoch-validated incoming batch}
\State $K \gets \Call{DetectConflicts}{U_{\mathrm{send}} \cup Z_e,\ U_{\mathrm{in}}}$
\State \Call{Apply}{$U_{\mathrm{in}} \setminus K$} \Comment{apply non-conflicting incoming state}
\ForAll{$\chi \in K$} \State \Call{Resolve}{$\chi$, handler registered in $M_G$} \EndFor
\State $a_e \gets \max\big(\{a_e\} \cup \{\, p > a_e : \forall q \in (a_e, p],\ q \in \mathit{Ack}_e \ \wedge\ q \notin \mathit{pos}(Z_e) \,\}\big)$
\State \Call{PersistAndCompact}{$\mathit{WAL}_e,a_e,\mathit{Ack}_e,Z_e$}
\State \Call{RefreshFreshnessMetadata}{$e,v_g$}
\If{$Z_e = \emptyset$ \textbf{and} $\{u \in \mathit{WAL}_e : \mathit{pos}(u) > a_e\} = \emptyset$ \textbf{and} every replica meets its bound relative to $v_g$}
  \If{\Call{MarkEligibleIfEpoch}{$e,v_g$}} \State \Return \Call{EligibleAt}{$v_g$}
  \Else \State \Return \Call{RetryReintegration}{} \Comment{epoch changed; $e$ remains excluded}
  \EndIf
\Else
  \State \Call{MarkPartiallyEligible}{$e$}; \quad \Return \Call{Partial}{}
\EndIf
\end{algorithmic}
\end{algorithm}

Incoming non-conflicting updates are applied before eligibility can be granted. The watermark advances only over a contiguous acknowledged, non-quarantined prefix; quarantined records block progression at their own positions. $\Call{PersistAndCompact}{\cdot}$ durably commits the watermark and recovery state, compacts only positions at or below it, and removes those positions from $\mathit{Ack}_e$ in crash-safe order. The recurrence extends the persisted watermark because acknowledged positions below it need no longer remain in $\mathit{Ack}_e$. If conflict resolution appends new outgoing records, the site remains partially eligible until a later pass acknowledges them. Partial eligibility permits only local operations whose own policy and consistency contracts are satisfied.

\FloatBarrier
\begin{Proposition}[Reintegration]\label{prop:reint}
Assume the coordinator-issued epoch model, the atomic conditional-mark and epoch-tagged admission semantics above, valid persistent recovery state, finite local and incoming update sets, a conflict handler that terminates, and finite completion of the calls in one invocation. Then the invocation terminates, possibly with retry rather than eligibility. For a completed synchronization pass: (i) the site has installed its target epoch $v_g$, which need not remain the coordinator's current epoch; (ii) every received update not involved in a conflict has been applied; (iii) no record whose acknowledgment is durably represented by $a_e$ or $\mathit{Ack}_e$ is selected for retransmission; (iv) compaction removes only acknowledged, non-quarantined records; and (v) a global-eligibility mark is granted only when the coordinator is still at $v_g$, no record is quarantined or outgoing unacknowledged, and every replica meets its bound relative to $v_g$. Eligibility under a later epoch requires revalidation.
\end{Proposition}

\begin{proof}
Each invocation processes finite update sets, its conflict handler
terminates, and its calls complete in finite time by assumption.
The algorithm contains no internal retry loop: an epoch mismatch
returns a retry result, while a rejected request, timeout, or failed
state update stops the pass under the stated failure semantics.
A retry constitutes a separate invocation. Hence, termination of
one invocation does not require the coordinator epoch to remain
stable or imply eventual eligibility.

For a completed synchronization pass, properties (i)--(v)
follow as explained below.

(i) If $v_e < v_g$, catalog application durably installs the catalog
at the target epoch and updates $v_e$; otherwise, the initial
assertion implies $v_e = v_g$. Thus the site has installed $v_g$.
The initial assertion concerns the epoch observed at the start
and does not establish that $v_g$ remains current.

(ii) The algorithm applies $U_{\mathrm{in}} \setminus K$ before
either eligibility-marking operation. Therefore, every received
update not involved in a detected conflict has been applied.

(iii) Validity of the persistent recovery state means, in
particular, that $a_e$ represents an acknowledged, non-quarantined
prefix and that $Z_e$ contains no record whose acknowledgment is
represented by $a_e$ or $\mathit{Ack}_e$.
The definition of $\mathit{Pending}$ excludes positions at or
below $a_e$ and positions in $\mathit{Ack}_e$. Consequently, both
inputs to the policy filter exclude records whose acknowledgments
are already known durably at selection time, and so does the
selected transmission set. Acknowledgment entries are pruned
only after the durable watermark represents their prefix.
This establishes the stated non-retransmission guarantee;
an acknowledgment lost before being recorded locally may still
necessitate retransmission and receiver-side deduplication.

(iv) The old watermark prefix is safe by the recovery-state
invariant. Every position added to that prefix must belong to
$\mathit{Ack}_e$ and must not belong to $\mathit{pos}(Z_e)$.
The extended prefix therefore contains only acknowledged,
non-quarantined records. Since compaction is restricted to this
prefix and persists the recovery state in crash-safe order,
it removes only safe records.

(v) The local guard requires an empty quarantine, no remaining
outgoing records above the watermark, and replica freshness
within the bounds relative to $v_g$. Serialization with relevant
local state changes preserves this guard through the conditional
mark. The operation \textsc{MarkEligibleIfEpoch} compares $v_g$
with the coordinator's current epoch and grants eligibility
atomically with respect to epoch advancement. A successful mark
therefore establishes all conditions in (v) at that operation;
an epoch mismatch grants no eligibility and returns retry.
The successful eligibility record is tagged with $v_g$, so a
subsequent epoch advance invalidates it for new global-plan
admission until revalidation. If the operation's response is
lost, participation remains conditional on resolving its durable
coordinator status, as required by the stated failure semantics.

These conclusions concern protocol state and admission safety.
Convergence of replica values still depends on the conflict
handler, and repeated epoch changes or permanent communication
failure need not lead to eventual global eligibility.
\end{proof}

\subsection{Transaction and Consistency Model}\label{sec:consistency}

EA-DBMS classifies both data and operations according to the consistency classes detailed in Table~\ref{tab:consistency}. This classification ensures that no operation is subjected to a stronger consistency model than its semantics necessitate. Strong global consistency remains accessible, but it is deployed exclusively where application semantics or policy explicitly demand~it.

\begin{table}[!htbp]
\centering\small
\caption{Policy-driven consistency classes.}\label{tab:consistency}
\begin{tabularx}{\textwidth}{llX}
\toprule
\textbf{Class} & \textbf{Name} & \textbf{Description and Example} \\
\midrule
C0 & Edge-local ACID & Transaction commits locally on one edge site; e.g., local telemetry insertion. \\
C1 & Asynchronous replication & Local commit followed by background synchronization; e.g., sensor logs. \\
C2 & Bounded staleness & Reads are allowed if replica freshness is within a configured bound; e.g., operational dashboards. \\
C3 & Coordinated global consistency & Commit requires regional or cloud coordination; e.g., inventory reservation or financial transfer. \\
\bottomrule
\end{tabularx}
\end{table}

Offline C0/C1 admission requires a pre-authorized local contract whose validity covers the disconnection period, together with the required local durability and conflict-handling rules. A cached policy cannot establish that no remote revocation has occurred. If the application requires a current authoritative policy check, that operation must remain unavailable while the check cannot be completed. This is distinct from the snapshot-relative routing guarantee for C2.

\subsection{Replication, Synchronization, and Conflict Handling}

Each edge site $e$ maintains a local write-ahead log.

\begin{equation}
\mathit{WAL}_e = \{u_1, u_2, \ldots, u_m\},
\end{equation}

\noindent Each update $u_i$ within this log records a partition identifier, transaction identifier, logical timestamp, schema version, and conflict metadata. Synchronization unfolds across four distinct stages: log selection, policy verification, transfer and application, and finally acknowledgment accompanied by log compaction. Conflict detection may utilize versioned records, logical timestamps, vector clocks, transaction logs, or application-defined conflict handlers. EA-DBMS intentionally refrains from prescribing a singular conflict-resolution algorithm, as correct resolution is inherently dependent on data type and specific application semantics.

\subsection{Recovery and Reintegration}

Local recovery uses write-ahead logging, checkpoints, and durable metadata. Distributed reintegration follows Algorithm~\ref{alg:reint} and Proposition~\ref{prop:reint}. A site with quarantined records or outdated replicas is excluded from global plans; it may still serve local reads whose policy, freshness, and consistency contracts permit them.

\FloatBarrier
\section{Results}\label{sec:results}

\subsection{Requirement Traceability}
Table~\ref{tab:coverage} maps the requirements in Table~\ref{tab:reqs} to mechanisms specified in the EA-DBMS architecture. This mapping serves as a design-level verification. It does not constitute evidence of runtime behavior. Because the requirements are defined in this study, the table's purpose is to demonstrate that each requirement has an assigned architectural mechanism.

\begin{table}[!htbp]
\centering\small
\caption{Traceability of requirements to EA-DBMS mechanisms.}\label{tab:coverage}
\begin{tabularx}{\textwidth}{lX}
\toprule
\textbf{Requirement} & \textbf{EA-DBMS Mechanism} \\
\midrule
R1 Local autonomy & Local catalog cache, local executor, local transaction manager \\
R2 Declarative query support & SQL or SQL-like query interface and hierarchical query planner \\
R3 Distributed metadata & PADEC with versioned distributed catalog metadata \\
R4 Locality-aware planning & Cost model of Equation~(\ref{eq:cost}); Algorithm~\ref{alg:plan} \\
R5 Policy-driven consistency & C0--C3 consistency classes; Algorithm~\ref{alg:route} for C2 reads \\
R6 Synchronization & Versioned write-ahead log, log shipping, conflict detection \\
R7 Recovery & Local checkpoints, log replay, catalog-epoch comparison, Algorithm~\ref{alg:reint}, Proposition~\ref{prop:reint} \\
R8 Governance & Policy registry, privacy labels, access metadata, audit metadata; policy filter of Algorithm~\ref{alg:plan}, Proposition~\ref{prop:filter} \\
\bottomrule
\end{tabularx}
\end{table}

\subsection{Complexity of Policy-Constrained Operator Placement}\label{sec:complexity}

This section characterizes the planning problem formalized in Definition~\ref{def:pcop}. The reductions employed are standard. Their value lies in situating the catalog-driven planning task within established complexity classes. This placement, in turn, separates the portion of the architecture that an optimizer can solve exactly from general instances for which scalable implementations may use heuristics or more expensive exact search.

\begin{Theorem}[Feasibility under binding capacities]\label{thm:feas}
Deciding whether a placement satisfying constraints~(\ref{eq:pcop-policy}) and~(\ref{eq:pcop-cap}) exists is NP-complete and remains so in the strong sense, when the number of sites $|N|$ is part of the input. This already holds for a single resource dimension ($\gamma = 1$), zero execution costs, unrestricted admissible sets, and an operator graph that is a path---hence a tree---with zero data volumes. Consequently, no pseudo-polynomial-time algorithm exists for the general problem unless $\mathrm{P} = \mathrm{NP}$.
\end{Theorem}

\begin{proof}
Membership in NP is immediate: a placement $\pi$ is a certificate of size $O(k \log |N|)$, and constraints~(\ref{eq:pcop-policy})--(\ref{eq:pcop-cost}) are checkable in time $O((k + |N|)\gamma + |E|)$.

For hardness, reduce from 3-PARTITION, which is NP-complete in the strong sense (\cite{garey1979computers}, problem SP15). An instance consists of a multiset $\{a_1,\dots,a_{3m}\}$ of positive integers and a bound $b$ with $\sum_i a_i = m b$ and $b/4 < a_i < b/2$ for every $i$; the question is whether it can be partitioned into $m$ triples each summing to $b$. Construct a PCOP instance with $\gamma = 1$; sites $N = \{n_1,\dots,n_m\}$ with $R(n_j) = b$; operators $O = \{o_1,\dots,o_{3m}\}$ with $r(o_i) = a_i$ and $A(o_i) = N$; edges $E = \{(o_i,o_{i+1}) : 1 \le i < 3m\}$ with $d \equiv 0$; $w \equiv 0$; $c(n,n') = 1$ for $n \ne n'$; and $B = 0$. The construction is polynomial, $|N| = m$ grows with the instance, and $G$ is a path.

If a 3-partition exists, placing the operators of each triple on a distinct site satisfies~(\ref{eq:pcop-cap}) with equality, and~(\ref{eq:pcop-cost}) holds because all data volumes are zero. Conversely, any feasible placement gives each site a subset of total demand at most $b$; since total demand equals total capacity $mb$, every site is filled exactly, and $b/4 < a_i < b/2$ forces exactly three operators per site, inducing a 3-partition. (The correspondence is many-to-one, since permuting sites yields the same partition, but the yes-instances coincide, which is what the reduction requires.) The numerical values are bounded by a polynomial in the size of the 3-PARTITION instance, so the reduction preserves strong NP-completeness.
\end{proof}

\begin{Proposition}[Fixed number of sites]\label{prop:fixedsites}
For every fixed $|N| \ge 2$, feasibility under constraints~(\ref{eq:pcop-policy}) and~(\ref{eq:pcop-cap}) is NP-complete in the ordinary sense, already for a single resource dimension. If in addition the number of resource dimensions $\gamma$ is fixed and all demands and capacities are integers, feasibility is solvable in pseudo-polynomial time
\begin{equation}\label{eq:dpbound}
O\!\left(k\,|N| \prod_{n \in N} \prod_{j=1}^{\gamma} \big(R(n)_j + 1\big)\right)
\end{equation}
by dynamic programming over residual-capacity vectors. For $|N| = 1$, feasibility is decidable in linear time.
\end{Proposition}

\begin{proof}
Membership in NP is as in Theorem~\ref{thm:feas}. Hardness for $|N| = 2$ and $\gamma = 1$ follows from PARTITION (\cite{garey1979computers}, problem SP12): take two sites with $R(n_1)=R(n_2)=\tfrac12\sum_i a_i$, one operator per integer $a_i$, and $A(o)=N$; a feasible placement is exactly a partition into two equal-sum subsets. For any fixed $|N| = m > 2$, pad that instance with $m-2$ further sites of capacity $0$; since every demand is strictly positive, no feasible placement uses a padded site, so the yes-instances are unchanged and hardness carries to every fixed site count above two. Instances with $\gamma > 1$ contain the $\gamma = 1$ case by setting the extra dimensions to zero demand and unit capacity.

For the algorithm, fix an order on the operators and maintain the set of residual-capacity vectors reachable after each prefix. A residual vector records, for each site $n$ and each dimension $j$, a value in $\{0,1,\dots,R(n)_j\}$, so at most $\prod_n \prod_j (R(n)_j+1)$ distinct states arise; each of the $k$ operators is tried at each of at most $|N|$ admissible sites, giving the bound of Equation~(\ref{eq:dpbound}). It is polynomial in the numeric values but not in their binary encoding, i.e.,\ pseudo-polynomial, and the state space is finite only because the values are integral. Rational instances are reduced to integral ones by scaling all demands and capacities by their least common denominator; this preserves the yes-instances, and the bound is then stated in terms of the scaled integers. For $|N|=1$, feasibility requires $n_1\in A(o)$ for every operator as well as $\sum_o r(o) \le R(n_1)$ componentwise; both checks are linear in the input representation.
\end{proof}

Theorem~\ref{thm:feas} and Proposition~\ref{prop:fixedsites} collectively demonstrate that edge resource constraints alone---in\-de\-pen\-dent of privacy policies, communication costs, cost objectives, or plan structures more complex than a chain---are sufficient to render catalog-driven admission NP-hard as a problem class for any site count greater than one; only the single-site case remains linear. Strong intractability, which precludes a pseudo-polynomial algorithm unless $\mathrm{P}=\mathrm{NP}$, is confirmed when the number of candidate sites is part of the input, the typical scenario for a fleet of edge nodes. The theorem establishes this direction only and does not prove that an unbounded site count is the exclusive source of strong hardness. In contrast, for a fixed, small number of sites and a fixed number of resource dimensions, the problem is merely NP-complete, and a pseudo-polynomial dynamic program becomes available. This constitutes a practical distinction even though a polynomial-time exact solution to either general class would imply $\mathrm{P}=\mathrm{NP}$. The following result further shows that communication cost alone is also sufficient to induce hardness, provided capacities are slack and three or more candidate sites exist.

\begin{Theorem}[Cost minimization across three or more sites]\label{thm:multiway}
With slack capacities, zero execution costs, and symmetric unit communication cost ($c(n,n') = 1$ for $n \ne n'$), deciding whether a placement of cost at most $B$ exists is NP-hard whenever $|N| \ge 3$; it remains NP-hard for $|N| = 3$ even with unit data volumes. The only constraints used are the per-operator site restrictions $A(o)$, which in EA-DBMS arise from data ownership and privacy labels.
\end{Theorem}

\begin{proof}
Reduce from MULTITERMINAL CUT, which is NP-hard for every fixed number of terminals $k \ge 3$, and MAX SNP-hard already at $k = 3$ with unit edge weights \cite{dahlhaus1994complexity}. Given a graph $H = (V,F)$ with edge weights $u(f)$ and terminals $t_1,\dots,t_k$, construct a PCOP instance with $O = V$; for each undirected edge $\{o,o'\} \in F$ one directed edge $(o,o') \in E$ with $d(o,o') = u(\{o,o'\})$; $N = \{n_1,\dots,n_k\}$; $c(n,n') = 1$ for $n \ne n'$; $w \equiv 0$; $R(n) = \sum_{o \in O} r(o)$ for every $n$, so capacities are slack; $A(v) = N$ for every non-terminal $v$; and $A(t_j) = \{n_j\}$ for every terminal.

A placement $\pi$ is then exactly a partition of $V$ into $k$ parts with $t_j$ in part $j$, and its cost equals the total weight of edges whose endpoints fall in different parts, i.e.,\ the weight of the corresponding multiterminal cut. Hence a placement of cost at most $B$ exists if and only if $H$ admits a multiterminal cut of weight at most $B$.
\end{proof}

The assignment $A(t_j) = \{n_j\}$ is not an artifact of the reduction; it represents the standard situation in which a scan operator must execute where its data partition resides, or an operator handling privacy-labeled data must remain confined within a single administrative domain. The corresponding tractable cases are equally concrete.

\begin{Proposition}[Two candidate sites]\label{prop:twosite}
If $|N| = 2$, every $A(o)$ is nonempty, and capacities are slack, minimizing the objective of~(\ref{eq:pcop-cost}) is solvable in polynomial time by a single minimum $s$--$t$ cut computation. Symmetry of $c$ is not required.
\end{Proposition}

\begin{proof}
First, reject any instance with an empty admissible-site set as infeasible. For the remaining instances, extend Stone's module-assignment construction \cite{stone1977multiprocessor} to directed capacities. Build a network with a source $s$ representing $n_1$, a sink $t$ representing $n_2$, and one internal vertex per operator. For each $o$, add an arc $(s,o)$ of capacity $w(o,n_2)$ and an arc $(o,t)$ of capacity $w(o,n_1)$; if $A(o) = \{n_1\}$ give $(s,o)$ infinite capacity, and if $A(o) = \{n_2\}$ give $(o,t)$ infinite capacity. For each $(o,o') \in E$ add the arc $(o,o')$ of capacity $d(o,o')\,c(n_1,n_2)$ and the arc $(o',o)$ of capacity $d(o,o')\,c(n_2,n_1)$.

Finite $s$--$t$ cuts and policy-valid placements are in bijection. Given a finite cut $(S,T)$ with $s \in S$, set $\pi(o) = n_1$ if $o \in S$ and $\pi(o) = n_2$ otherwise; finiteness forces $\pi(o) \in A(o)$. The cut contains $(o,t)$, of capacity $w(o,n_1)$, exactly when $\pi(o)=n_1$, and $(s,o)$, of capacity $w(o,n_2)$, exactly when $\pi(o)=n_2$. For a dataflow edge $(o,o')$: if $\pi(o)=n_1$ and $\pi(o')=n_2$ the cut contains the forward arc, of capacity $d(o,o')c(n_1,n_2)$, which is exactly the cost incurred; if $\pi(o)=n_2$ and $\pi(o')=n_1$ it contains the reverse arc, of capacity $d(o,o')c(n_2,n_1)$, again the cost incurred; and if the two agree, neither arc crosses the cut and no cost is incurred. Summing gives capacity equal to $\mathit{Cost}(\pi)$. Conversely, every policy-valid $\pi$ induces the cut $S = \{s\} \cup \pi^{-1}(n_1)$, whose capacity equals $\mathit{Cost}(\pi)$ by the same accounting. Minimum cut and minimum-cost placement therefore coincide, and a minimum cut in a directed network is computable in polynomial time.
\end{proof}

\begin{Proposition}[Tree-shaped plans]\label{prop:tree}
Let capacities be slack and let the \textit{undirected} graph underlying $G$ be a forest. Then a minimum-cost policy-valid placement is computable exactly in time $O(k\,|N|^2)$ and space $O(k|N|)$ by dynamic programming. No orientation of the dataflow edges is required: each component is rooted arbitrarily for the recursion, while every dataflow edge retains its own direction and volume inside the cost term.
\end{Proposition}

\begin{proof}
Root each component arbitrarily and let $\mathit{ch}(o)$ denote the children of $o$ in that rooting, which need not agree with dataflow direction. For an undirected tree edge $\{o',o\}$ write
\begin{equation}
\delta(o',o,n',n) = d(o',o)\,c(n',n) + d(o,o')\,c(n,n'),
\end{equation}
using the extension of $d$ to non-edges in Definition~\ref{def:pcop}. Each direction is charged at its own coefficient, which matters because $c$ is not assumed symmetric; antiparallel edges contribute the two terms separately, and a direction that carries no edge contributes zero. For $n \in A(o)$ define $f(o,n)$, the minimum cost of the subtree rooted at $o$ given $\pi(o) = n$:
\begin{equation}
f(o,n) = w(o,n) + \sum_{o' \in \mathit{ch}(o)} \ \min_{n' \in A(o')} \Big[ f(o',n') + \delta(o',o,n',n) \Big],
\end{equation}
with the convention that a minimum over an empty set is $+\infty$. In a tree the subtree rooted at $o'$ interacts with the rest of the plan only through the single undirected edge $\{o',o\}$, whose entire cost contribution is $\delta$, so the inner minimizations are independent across children and the recurrence is exact. This is why no in-arborescence orientation is needed, and why the relaxation in Algorithm~\ref{alg:plan} is admissible: that relaxation forms the undirected graph $\widetilde{G}$ of Equation~(\ref{eq:omega}), whose components need not have a unique sink, and the directions and per-direction volumes it aggregates for the spanning-forest selection are re-entered here by $\delta$. Evaluating it visits each operator once and each ordered site pair once per tree edge, giving $O(k|N|^2)$ time and $O(k|N|)$ space. The optimum is $\min_{n \in A(\mathit{root})} f(\mathit{root},n)$, finite exactly when a policy-valid placement exists; the placement is recovered by back-pointers. No term of the objective couples two components, so running the recurrence per component and summing the optima is exact, and the total work remains $O(k|N|^2)$ because the components partition the operators.
\end{proof}

\begin{Proposition}[Soundness of policy filtering]\label{prop:filter}
Under the snapshot and site-separability assumptions of Section~\ref{sec:formal}, Phase 1 of Algorithm~\ref{alg:plan} runs in time $O(k|N|)$ and never removes a feasible placement: if it returns $\bot^{\mathrm{inf}}$, the instance has no placement satisfying constraint~(\ref{eq:pcop-policy}).
\end{Proposition}

\begin{proof}
The filter computes $A(o)$ exactly as defined in Definition~\ref{def:pcop}, evaluating a constant number of catalog predicates for each of the $k|N|$ operator--site pairs. Any placement satisfying~(\ref{eq:pcop-policy}) assigns each $o$ to some $n \in A(o)$; if some $A(o) = \emptyset$, no such assignment exists. The forced one-site branch is sound for the same reason: when $\bigcup_o A(o)$ is a singleton, every placement satisfying~(\ref{eq:pcop-policy}) is the forced one, so if that placement violates~(\ref{eq:pcop-cap}) the instance is infeasible.
\end{proof}

\begin{Corollary}[Two independent sources of hardness]\label{cor:tiers}
As a problem class, PCOP has two independent sources of hardness.
(i) With binding capacities, feasibility is strongly NP-complete when
$|N|$ is part of the input and NP-complete in the ordinary sense for
each fixed $|N| \ge 2$. For fixed $|N|$ and fixed resource dimension
$\gamma$, integer demands and capacities admit the pseudo-polynomial
dynamic program of Proposition~\ref{prop:fixedsites}; consistently scaled rational inputs
are covered with the bound expressed in the scaled values.
(ii) With slack capacities and at least three candidate sites, cost
minimization is NP-hard on general operator graphs.
Polynomial-time exact solutions are available for a single surviving
admissible site, subject to its capacity check; for slack capacities
when the undirected graph underlying the operator graph is a forest,
by Proposition~\ref{prop:tree}; and for slack capacities with two surviving sites,
by Proposition~\ref{prop:twosite}. These are sufficient conditions for tractability,
not an exhaustive characterization.
\end{Corollary}

Corollary~\ref{cor:tiers} simultaneously refines and qualifies the assertion that EA-DBMS generalizes hybrid client--cloud execution. The hybrid model assigns each operator to one of two available sites and operates on well-provisioned hardware; consequently, both escape clauses are satisfied, enabling the use of an exact optimizer. In contrast, the four-tier model detailed in Table~\ref{tab:tiers} generally presents more than two candidate sites and, critically, schedules execution on resource-constrained edge nodes where condition (i) becomes applicable. Since bounded resources constitute a defining characteristic of the edge computing environment, the architectural planning problem inherently falls into the computationally hard complexity class. This classification stems from the setting's intrinsic properties rather than from incidental factors. The statement pertains to the class to which the deployment model belongs, not a claim that any particular deployment's instances are hard. These subclasses provide explicit conditions for selecting an exact branch; their prevalence in target workloads remains to be measured.

\subsection{Numerical Evaluation of the Analytical Model}\label{sec:numerical}

The models established in Sections~\ref{sec:querypath} and~\ref{sec:writepath} are evaluated using the parameter set defined in Table~\ref{tab:params} and  assumptions A1 through A7. These results represent predictions derived from a closed-form model, where inputs consist of measurements from separate systems, documented proxy values, and explicitly stated assumptions; no direct measurement of the EA-DBMS itself is incorporated. These predictions are reported because a conditional prediction with explicitly declared parameters can be verified and potentially refuted. The complete script that generated every numerical result and figure is available as Supplementary Material.

\subsubsection{Read Path: The Locality Benefit Has a Threshold}\label{sec:readpath}

The read-path benefit is defined as $\Delta_{\mathrm{read}} = T^{\mathrm{read}}_{\mathrm{cloud}} - T^{\mathrm{read}}_{\mathrm{edge}}$. Subtracting Equation~(\ref{eq:readedge}) from Equation~(\ref{eq:readcloud}) causes the device--edge latency term to cancel, as the client must communicate with the edge node in both scenarios, yielding the expression

\begin{equation}\label{eq:deltaread}
\Delta_{\mathrm{read}} = L^{\mathrm{inc}}_{ec} + T_{\mathrm{cloud}} + S_{\mathrm{result}}\!\left(\frac{1}{B_{cd}} - \frac{1}{B_{ed}}\right) - T_{\mathrm{cat}} - T_{\mathrm{local}}.
\end{equation}

Consequently, execution at the edge yields a lower latency if and only if

\begin{equation}\label{eq:threshold}
T_{\mathrm{local}} + T_{\mathrm{cat}} \;<\; L^{\mathrm{inc}}_{ec} + T_{\mathrm{cloud}} + S_{\mathrm{result}}\!\left(\frac{1}{B_{cd}} - \frac{1}{B_{ed}}\right),
\end{equation}

Here, $T_{\mathrm{cat}}$ is the additional PADEC-specific critical-path cost defined in A2; native metadata work remains in $T_{\mathrm{local}}$, and removing any identified duplicated interval $\omega$ would raise the admissible bound on $T_{\mathrm{local}}$ by $\omega$.

Under baseline parameters, the right-hand side of Equation~(\ref{eq:threshold}) is 31.8~ms. A 10~ms proxy catalog cost leaves 21.8~ms for local execution, within the published 15--81~ms range for aggregation queries on Raspberry Pi 4-class hardware \cite{grzesik2020comparative}. At $T_{\mathrm{local}}=40$~ms, the edge path is 18.2~ms slower than the cloud path. At the low end of the execution range (15~ms), it saves 6.8~ms, or 16.0\% of the 42.5~ms cloud latency; at the high end (81~ms), it incurs a 59.2~ms penalty.

\begin{figure}[!htbp]
\centering
\includegraphics[width=0.86\textwidth]{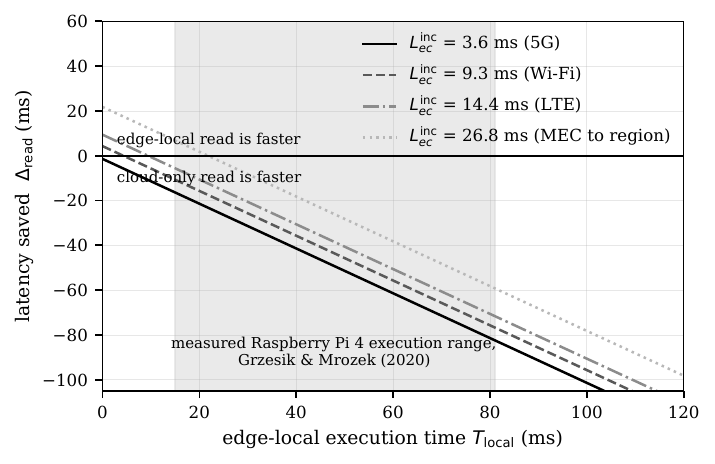}
\caption{Read-path benefit $\Delta_{\mathrm{read}}$ of Equation~(\ref{eq:deltaread}) as a function of edge-local execution time, for the four construct-matched paired values of $L^{\mathrm{inc}}_{ec}$ in Table~\ref{tab:paired}. Other parameters are at the baseline of Table~\ref{tab:params}, including the proxy catalog cost of 10~ms. The shaded band marks the range of measured aggregation-query execution times on a Raspberry Pi 4 \cite{grzesik2020comparative}; only the 26.8~ms curve is above zero anywhere inside it.}\label{fig:readbreak}
\end{figure}

The baseline analysis, however, employs the largest of the four construct-matched paired measurements for $L^{\mathrm{inc}}_{ec}$. Table~\ref{tab:paired} presents an evaluation of all four values. Given the 10 ms proxy catalog cost, the calculated bound on $T_{\mathrm{local}}$ falls below 15 ms for three of the four cases. This indicates that, across the measured performance range, no execution time in that range gives a modeled benefit under these conditions. Only the MEC-to-region increment of 26.8 ms permits a benefit, and only near the low end of the published DBMS execution-time range. Assuming instead an in-process catalog lookup costing 1 ms---a design target rather than a measured value---the potential benefit extends to two of the four cases. Under this scenario at baseline, the latency saving for a fast node increases from 6.8 ms to 15.8 ms. The crossover points for all four paired values are plotted in Figure~\ref{fig:readbreak}.

Three consequences emerge, each quantifiable in nature. First, the catalog must be inexpensive: rearranging Equation~(\ref{eq:threshold}) for a fast edge node ($T_{\mathrm{local}} = 15$~ms) under baseline conditions yields a maximum allowable catalog cost of 16.8~ms. Whether this bound is achievable remains an open question based on the existing literature. The available data---10~ms for a purpose-built standalone catalog engine and approximately 250~ms and 1500~ms for two general-purpose table-format catalogs \cite{oh2025treecat}---report catalog \textit{commit} latency, a distinct code path from metadata lookup that bounds it in neither direction. A design optimized for reads could commit slowly while looking up quickly, and the reverse is equally plausible. Consequently, these values serve only as labeled sensitivity anchors spanning two orders of magnitude, without supporting inferences about any specific catalog design satisfying the bound. The question remains unresolved until lookup latency is measured directly, which is why Appendix~\ref{sec:bench} prioritizes it as the initial prototype measurement. A remote catalog service loses the modeled advantage only if its actual query-path cost exhausts this budget; its location alone does not decide the inequality. Second, a slower edge node becomes advantageous only across extended wide-area paths: with $T_{\mathrm{local}} = 81$~ms, Equation~(\ref{eq:threshold}) requires $L^{\mathrm{inc}}_{ec} > 86.0$~ms for a strict latency gain, a value substantially exceeding the range of the four available paired measurements.

Data on absolute client-to-cloud reachability locate these values along the longest intercontinental routes \cite{corneo2021clouds}. This, however, serves as an illustrative scenario rather than as construct-matched evidence for a specific increment, given that such measurements are not paired against a corresponding edge path. Third, and most critically, the available evidence does not broadly support the read-path locality proposition. It applies in one out of four measured deployment configurations when using the proxy catalog cost, and in two out of four under an aspirational cost model. Consequently, the architectural justification relies on the aggregation path, on availability during disconnection, and on governance, not on read latency.

\subsubsection{Aggregation Path: A Volume Threshold}\label{sec:aggpath}

A comparison of Equations~(\ref{eq:aggcloud}) and~(\ref{eq:aggedge}) under homogeneous conditions shows the shared transport term $L^{\mathrm{tr}}_{ec}$ canceling out. This cancellation explains why isolating it from the read-path increment leaves the threshold unchanged. Hierarchical aggregation proves faster precisely when the volume of data transmitted surpasses

\begin{equation}\label{eq:sstar}
S^{*} = \frac{\big(T_{\mathrm{local}} + T_{\mathrm{cat}} + T_{\mathrm{merge}} - T_{\mathrm{cloud}}\big)\, B_{ec}}{1 - \rho}.
\end{equation}

The formulation in~(\ref{eq:sstar}) specifies the interpretation of the result: local reduction requires local computation time, and the exchange rate is governed by uplink bandwidth. Consequently, higher uplink speeds render edge aggregation \textit{less} appealing, as they reduce the cost of the cloud alternative. Since $S^{*}$ varies linearly with $B_{ec}$ and $B_{ec}$ serves as a \textsc{proxy} for the edge node's cloud path under assumption A6, the subsequent figures represent a scenario outcome for a cellular-backhauled edge node, rather than a threshold parameterized by a directly measured edge-to-cloud link. Under assumption A3, when a uniform compression factor $\alpha$ is applied to both paths, the equivalent threshold in uncompressed terms becomes $S^{*}/\alpha$ bits.

The reduction factor $\rho$ must represent a genuine \textit{local reduction} of data volume prior to transmission. Consequently, published storage-compression ratios cannot serve as admissible values. For instance, the 4.1:1 ratio reported for Apache IoTDB originates from a controlled benchmark comparing the size of persisted TsFiles against a computed raw data size \cite{wang2023iotdb}. Similarly, the frequently cited 95\% figure appears in the CompressIoTDB paper as an uncited, motivating remark concerning TsFile's existing compression capabilities, not as a result of that specific study \cite{tang2025improving}. Both figures describe compression equally available to a cloud-only processing strategy; under assumption A3, this availability does not discriminate between the local and cloud processing paths. The $\rho$ values employed in this analysis are instead taken from two published on-edge measurements. One source is the on-edge aggregation of vehicle telemetry, which achieves a volume reduction ranging from 2.0\% to 81.1\%, contingent upon the selected window length and sampling rate, corresponding to $\rho \in [0.189, 0.980]$ \cite{grzesik2022onedge}. A second source is anomaly-only transmission schemes, which can achieve a reduction factor of $\rho \approx 0.018$ \cite{karadas2026anomaly}.

\begin{figure}[!htbp]
\centering

\includegraphics[width=0.86\textwidth]{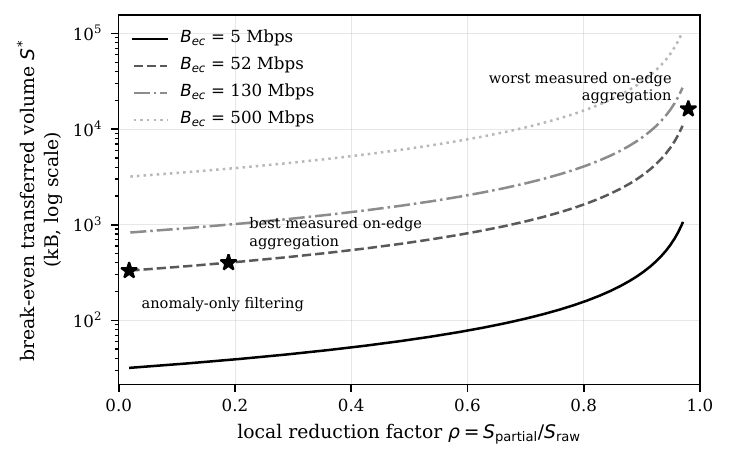}
\caption{Break-even transferred volume $S^{*}$ of Equation~(\ref{eq:sstar}) above which hierarchical aggregation is faster than shipping unreduced data, as a function of the local reduction factor $\rho$, for four uplink bandwidths. Stars mark reduction factors reported in the literature: anomaly-only transmission \cite{karadas2026anomaly} and the best and worst cases of on-edge aggregation of vehicle telemetry \cite{grzesik2022onedge}.}\label{fig:aggbreak}
\end{figure}

At the optimum measured aggregation ratio $\rho = 0.189$ and for the baseline edge node configuration, the calculated break-even threshold corresponds to a data transfer volume of $S^{*} = 401$ kB per aggregation window. This threshold varies substantially with node capability, spanning from 200 kB for a high-performance edge node to 729 kB for a slower one, and escalates to 16.25 MB under the least favorable measured ratio of $\rho = 0.980$. Consequently, citing a single numerical value would be unrepresentative. The more informative interpretation is that the threshold resides in the range of a few hundred kilobytes exclusively under conditions of favorable reduction ratios and baseline network bandwidth, whereas it becomes more than an order of magnitude greater under unfavorable conditions. Beyond this threshold, the performance advantage increases with transfer volume; for instance, at $\rho = 0.189$ and a baseline transport latency of 20 ms, the model yields latency ratios of $1.72\times$ for 1 MB and $5.17\times$ for 100 MB. However, these values are direct arithmetic outcomes of the fixed-compute assumption A4 and should not be interpreted as indicative of scaling behavior. The relationship between $S^{*}$ and $\rho$ across four distinct uplink bandwidths is illustrated in Figure~\ref{fig:aggbreak}.

\subsubsection{Workload Composition Bounds the Benefit}\label{sec:amdahl}

Let $\varphi$ denote the proportion of operations demanding globally coordinated (C3) consistency. For simplicity, assuming that \textit{all} remaining operations are edge-local reads---a simplification that omits consideration of the C0/C1 write path and C2 routed reads---the mean workload latency within an EA-DBMS framework is

\begin{equation}\label{eq:amdahl}
\overline{T}_{\mathrm{EA}} = (1-\varphi)\,T^{\mathrm{read}}_{\mathrm{edge}} + \varphi\, T^{\mathrm{write}}_{\mathrm{global}},
\end{equation}

The cloud-only baseline is derived by substituting $T^{\mathrm{read}}_{\mathrm{cloud}}$ into the analysis. Equation~(\ref{eq:c3}) remains identical under both architectural models when assumption A7 holds, meaning the achievable relative reduction follows an Amdahl-like formulation that approaches zero as $\varphi \rightarrow 1$. All evaluations in this subsection are performed under A7, with the sensitivity to its ingress term subsequently quantified. In numerical terms, the C3 path requires 142.9~ms at $\kappa=1$, 240.9~ms at $\kappa=2$, and 338.9~ms at $\kappa=3$, given a 98~ms inter-datacenter round-trip latency and a 20~ms ingress-to-coordinator delay. This cost spans a range from 73.9~ms to 764.9~ms when $\kappa$ and the inter-datacenter latency are varied jointly across their empirically measured intervals \cite{zhang2024fast}. At the baseline with $\kappa=2$, each C3 operation has a modeled latency of 240.9~ms and contributes $\varphi\times240.9$~ms to the mean of either architecture under A7. The absolute mean saving is $(1-\varphi)\times6.8$~ms for the fast-execution scenario; the saving per local read remains 6.8~ms.

\begin{figure}[!htbp]
\centering
\includegraphics[width=0.95\textwidth]{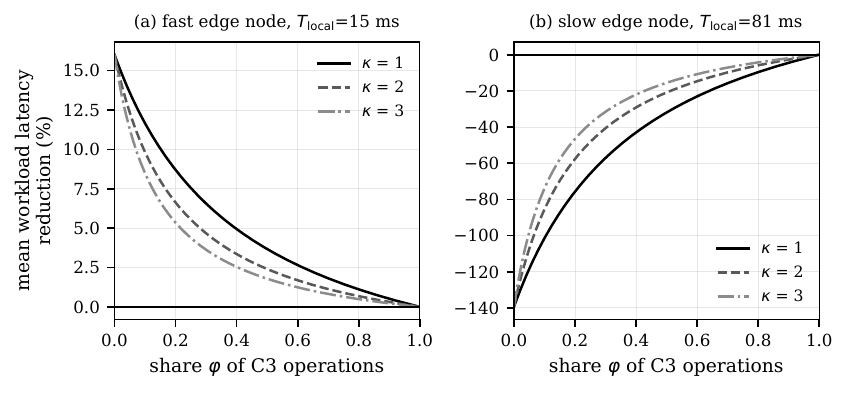}
\caption{Mean workload latency reduction predicted by Equation~(\ref{eq:amdahl}) as a function of the share $\varphi$ of globally coordinated (C3) operations, for (\textbf{a}) an edge node at the fast end and (\textbf{b}) the slow end of the measured execution range \cite{grzesik2020comparative}, and for coordination protocols requiring $\kappa \in \{1,2,3\}$ wide-area rounds \cite{taft2020cockroachdb,zhang2024fast}. All non-C3 operations are assumed to be edge-local reads.}\label{fig:amdahl}
\end{figure}

For a fast edge node, the mean-latency reduction declines from 16.0\% when $\varphi = 0$ to 9.8\% at $\varphi = 0.10$, 5.5\% at $\varphi = 0.25$, and 2.4\% at $\varphi = 0.50$; it falls below 10\% once $\varphi$ exceeds 0.0959. For a slow edge node, the reduction remains negative for all $\varphi < 1$. Both trends are plotted in Figure~\ref{fig:amdahl}. This crossover point depends on the ingress term, which acts as a \textsc{proxy} and appears only in the denominator. When $L^{\mathrm{tr}}_{ec} = 0$, representing an edge site that serves as the initial coordinator, the crossover occurs at $\varphi = 0.1036$. For the 20 ms baseline, it is 0.0959; at 50 ms, 0.0862; and at the top of the scenario range, 100 ms, 0.0737. These values are derived as closed-form solutions of Equation~(\ref{eq:amdahl}), not from grid searches. The ingress segment accounts for 8.3\% of the baseline C3 path latency. Consequently, this threshold is a scenario-dependent result, not a fixed measured constant. What survives the entire parameter range is the qualitative finding that a workload with just one coordinated operation in ten retains less than two-thirds of the latency benefit available at $\varphi = 0$, and not the third digit of any particular crossover.

For the modeled mixture of local reads and C3 operations, a small coordinated share preserves more of the read-path latency advantage. This result does not quantify workloads containing C0/C1 writes or C2 routed reads. Availability during cloud disconnection is a separate design objective (H3), absent from this mean-latency model.

A large $\varphi$ weakens the latency case in this modeled mixture; availability requirements can still motivate a separate evaluation of the architecture.

\subsubsection{One-at-a-Time Scenario-Span Sensitivity}\label{sec:sensitivity}

\begin{figure}[!htbp]
\centering
\includegraphics[width=\textwidth]{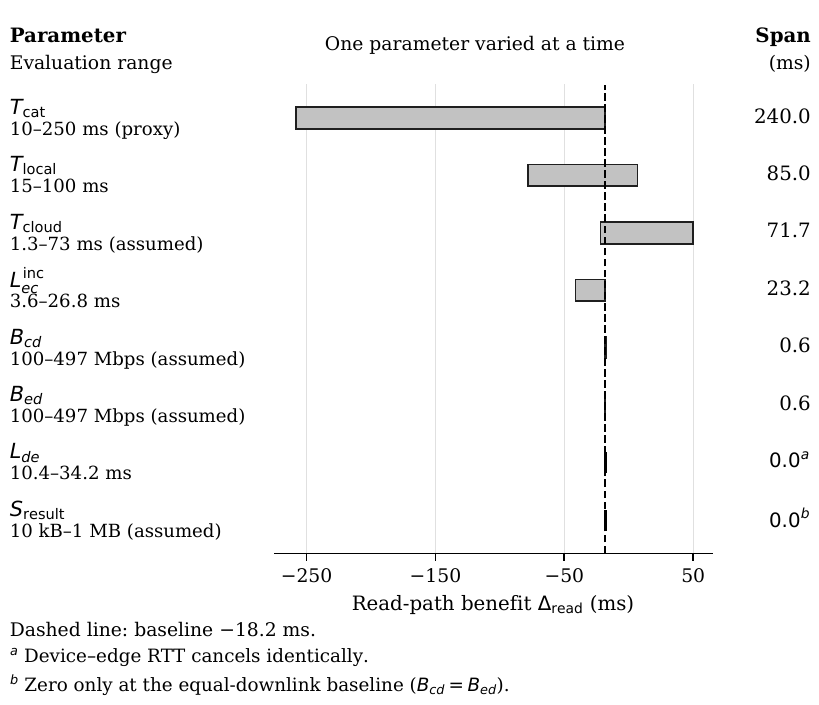}
\caption{One-at-a-time scenario spans of the read-path benefit $\Delta_{\mathrm{read}}$ when each parameter is varied across its evaluation range from Table~\ref{tab:params}---measured for some parameters, proxy or assumed for others---with the others held at baseline. The dashed line marks the baseline value; the separate right-hand column reports each span in milliseconds. The device--edge latency $L_{de}$ has zero span because it cancels identically between Equations~(\ref{eq:readcloud}) and~(\ref{eq:readedge}); the result size has zero span only at the equal-downlink baseline $B_{cd} = B_{ed}$, and not away from it.}\label{fig:sensitivity}
\end{figure}

Equation~(\ref{eq:deltaread}) is affine, featuring unit coefficients for its four latency and execution-time variables. Consequently, the model exhibits equal sensitivity per millisecond to the catalog cost and to the wide-area increment: $\partial \Delta_{\mathrm{read}} / \partial T_{\mathrm{cat}} = -1 = -\,\partial \Delta_{\mathrm{read}} / \partial L^{\mathrm{inc}}_{ec}$. The relationship is not linear for the two bandwidth parameters, which appear in reciprocal form. Figure~\ref{fig:sensitivity} thus does not represent a ranking of absolute physical influence. Instead, it varies a single parameter across its evaluation range defined in Table~\ref{tab:params} while fixing the others at baseline values, then ranks the resulting spans of the output.

Those spans represent \textit{scenario} widths rather than calibrated uncertainty intervals, a distinction that is essential for interpreting the figure. The catalog range is anchored on published catalog \textit{commit} latencies; as argued in Section~\ref{sec:params}, these values do not bound lookup latency in either direction. Its upper bound is defined by Iceberg at 250~ms. The third published value, 1500~ms for Delta Lake, has been excluded because placing it on the same axis would compress every other bar to the point of invisibility. Including it would expand the catalog span by approximately sixfold without altering any other aspect of the presentation. The remote-execution range is bounded by two measurements taken from systems and under conditions that are not directly comparable. No parameter in this analysis is assigned a probability distribution, and none of the displayed ranges should be interpreted as a confidence interval.

The figure establishes a ranking of spans across the selected scenarios; an assertion concerning \textit{empirical} uncertainty would require defensible probability distributions or empirically justified bounds, which the existing literature does not currently supply for these constructs. Interpreted accordingly: the catalog cost spans 240 ms, edge-local execution spans 85 ms, remote execution spans 71.7 ms, the paired client-side increment spans 23.2 ms, and each downlink transmission spans 0.6 ms. Two spans are precisely 0 ms, though for distinct reasons. The device--edge latency cancels \textit{identically} between Equations~(\ref{eq:readcloud}) and~(\ref{eq:readedge}), irrespective of the other parameters, serving as a useful internal validation of the model. The result size exhibits a zero span only \textit{at the equal-downlink baseline}, where $B_{cd} = B_{ed}$; this is a property of the chosen baseline condition, not an inherent identity, and the subsequent paragraph details the residual deviation from this point.

The two widest one-at-a-time spans among the parameters that are \textit{not} construct-matched are the \textsc{proxy} catalog cost, at 240~ms, and the \textsc{assumed} remote-execution time, at 71.7~ms. These are not the two widest spans overall, however: edge-local execution spans 85~ms, ranking second only to the catalog cost, and it is a \textsc{direct} measurement. The implication is therefore more specific than the general point that uncertainty dominates the model. Instead, it is that two of the three largest spans correspond to quantities that have not been measured for the specific construct the model requires. Four of the seven quantities in Equation~(\ref{eq:deltaread}) are non-\textsc{direct}. The other two among these four exhibit small or zero one-at-a-time spans, for a structural reason that merits clarification: because both read paths return an identical result to the same client, the result-size term appears as $S_{\mathrm{result}}(1/B_{cd} - 1/B_{ed})$ and \textit{cancels exactly} at the baseline, where the two downlink bandwidths are set equal. A zero one-at-a-time span in this case thus conceals an \textit{interaction} rather than indicating that result size is negligible, and this interaction must be interpreted in a two-sided manner. Sweeping both downlink bandwidths across the 100--497~Mbps range produces a residual variation of $\pm 0.6$~ms for a 10~kB result and $\pm 63.9$~ms for a 1~MB result.

The sign of the inequality is not established: although a cloud traversal path involves more network hops, potential access bottlenecks and routing variations can render the two downlink bandwidths equivalent or even invert their ordering. Both values are derived from a single shared measurement, so there is no basis for assuming $B_{cd} < B_{ed}$. What is established is the magnitude. At 1~MB, the residual term exceeds every \textit{baseline} component in the equation---though not every possible value that catalog access cost and edge execution time can take across their full ranges. Consequently, the read-path conclusions depend on small result payloads; the small-result baseline conclusions do not extend to megabyte-scale results without accounting for the two downlinks; Equation~(\ref{eq:deltaread}) includes this interaction. Within the entire model, eight of the sixteen parameters are non-\textsc{direct}: four \textsc{proxy} and four \textsc{assumed}. Two of the three widest scenario ranges originate not from edge-network behavior but from quantities that remain unmeasured for the specific construct the model requires. One of these, catalog access latency, is precisely the metric on which a catalog-centric architecture succeeds or fails. Measuring it therefore constitutes the primary task for a prototype (Appendix~\ref{sec:bench}). Until such measurement is obtained, the read-path conclusions presented in Section~\ref{sec:readpath} should be regarded as bounded by that parameter range rather than as definitively settled.

\subsection{Illustrative Scenarios}

Table~\ref{tab:scenarios} presents four representative scenarios to illustrate the architectural workflow. Each entry specifies the operational mechanism for the scenario and the condition under which the described behavior occurs. This format frames the table as a series of conditional statements rather than as definitive claims about actual deployments. The scenarios are selected to engage distinct components of the design and to highlight different necessary preconditions. The smart factory scenario depends on the aggregation threshold defined in Equation~(\ref{eq:sstar}) and consequently on the ratio between the raw data volume generated by a window and the summarized output it yields. The smart-city case hinges on plan geometry and capacity constraints, thereby determining which tractable subclass from Section~\ref{sec:complexity} applies to a given instance. The healthcare scenario is governed by the policy filter, which narrows the set of accessible sites $A(o)$ to a strict subset. Finally, the inventory management case depends on the coordinated share parameter $\varphi$. As established in Section~\ref{sec:amdahl}, this parameter bounds the maximum attainable benefit regardless of the speed of the edge tier. These four scenarios are not evaluated in this context; their purpose is to demonstrate how the mechanisms integrate and where each precondition applies. They do not serve as evidence of performance, completeness, or the hypotheses outlined in Section~\ref{sec:hyp}. Section~\ref{sec:whereuse} turns the same preconditions into a deployment recommendation.

\subsection{Status of the Hypotheses}\label{sec:hypstatus}

Table~\ref{tab:hyp} documents the current findings for each hypothesis from Section~\ref{sec:methods}, along with aspects that remain unresolved. The table distinguishes design support and conditional analytical results from empirical confirmation; its empirical test is assigned to the protocol of Appendix~\ref{sec:bench}.

\begin{table}[!htbp]
\centering\small
\caption{Representative scenarios and architectural behavior.}\label{tab:scenarios}

\begin{tabularx}{\textwidth}{lX}
\toprule
\textbf{Scenario} & \textbf{EA-DBMS Behavior} \\
\midrule
Smart factory & Machines generate high-frequency telemetry. The edge tier stores local telemetry, executes time-window queries, and synchronizes summaries to the cloud. Emergency dashboards remain operational during cloud disconnection. Whether telemetry volume per window exceeds the threshold of Equation~(\ref{eq:sstar}) is a deployment question, and is the check to make first. \\
Smart-city traffic monitoring & Traffic sensors are geographically partitioned. District edge sites compute local aggregates, regional sites merge summaries, and the cloud performs historical analytics. With an operator graph whose underlying undirected graph is a forest and has slack capacities, Proposition~\ref{prop:tree} provides an exact placement algorithm. When capacities bind, that guarantee no longer follows from the forest structure alone; the general capacity-constrained problem is NP-hard, although particular instances may remain tractable. \\
Healthcare field monitoring & Privacy labels prevent raw data from leaving the local domain unless policy permits, i.e.,\ $A(o)$ is a strict subset of $N$ for the affected operators. Edge-local processing supports immediate alerts, while cloud synchronization carries authorized summaries. Records the policy filter withholds are quarantined by Algorithm~\ref{alg:reint}. \\
Retail or warehouse inventory & Local stock updates commit locally, while cross-site reservations use coordinated consistency, illustrating coexistence of C0/C1 and C3 operation classes; the read/C3 mixture in Section~\ref{sec:amdahl} motivates measuring coordinated share, but does not quantify this local-write workload. \\
\bottomrule
\end{tabularx}

\end{table}

\begin{table}[!htbp]
\centering\small
\caption{Status of hypotheses H1--H5 after the analysis. Design and analytical support are distinguished from empirical validation.}\label{tab:hyp}
\renewcommand{\arraystretch}{1.15}

\begin{tabularx}{\textwidth}{>{\raggedright\arraybackslash}p{0.15\textwidth}>{\raggedright\arraybackslash}X>{\raggedright\arraybackslash}X}
\toprule
\textbf{Hypothesis} & \textbf{Established Here} & \textbf{Requires Validation} \\
\midrule
H1 Locality & The edge plan omits the wide-area term; Equation~(\ref{eq:threshold}) predicts a latency gain in one of four paired network scenarios at the 10~ms proxy catalog cost and the fast end of the execution range & Whether matched deployment measurements satisfy the condition; incremental PADEC cost $T_{\mathrm{cat}}$ \\
H2 Transfer reduction & Volume reduction follows for any $\rho<1$; Section~\ref{sec:aggpath} gives the volume threshold above which it also reduces latency & Achievable $\rho$ for DBMS operators rather than application-level aggregation; scaling of $T_{\mathrm{local}}$ with volume \\
H3 Autonomy & Design level only: C0/C1 admission and local-commit conditions in Sections~\ref{sec:consistency} and~\ref{sec:writepath} & Availability under disconnection is not captured by the latency model and is not evaluated \\
H4 Governance & Design level only: the filter of Algorithm~\ref{alg:plan}, proved sound in Proposition~\ref{prop:filter} & Whether real policies are expressible as admissible-site sets; enforcement cost \\
H5 Reintegrability & Protocol-level: Algorithm~\ref{alg:reint} and Proposition~\ref{prop:reint} establish the state transitions and their guarantees & Convergence of replica values depends on the conflict handler, left open by design; not evaluated \\
\bottomrule
\end{tabularx}

\end{table}

\FloatBarrier
\section{Discussion}\label{sec:discussion}

EA-DBMS addresses edge data management as an architectural challenge for database systems. In cloud-centric models, data location is typically hidden behind managed service layers. At the edge, however, location emerges as a first-class optimization variable, directly influencing latency, bandwidth, privacy, availability, and consistency simultaneously.

The distributed catalog represents the core architectural innovation. Without such a catalog, edge nodes might store and process data, but query planning remains largely application-specific. With PADEC, the DBMS gains the ability to reason about data placement, partition ownership, replica freshness, local operator execution, and transfer policy constraints. This imposes distinctive metadata requirements: the catalog must be distributed, versioned, policy-aware, and sufficiently localized to operate under disconnection. Within the bounded comparison in Section~\ref{sec:priorart}, the cited descriptions do not establish a shared catalog interface integrating these properties across operator placement, local transaction admission, and reintegration.

The policy-driven consistency model is also a critical component. Edge workloads exhibit significant heterogeneity; certain data types can accommodate asynchronous synchronization, others require bounded staleness guarantees, and some operations necessitate global coordination. One consistency model is unlikely to suit all these requirements, so EA-DBMS records consistency specifications for both partitions and individual operations.

\subsection{Where EA-DBMS Is Recommended}\label{sec:whereuse}

The analysis selects candidate deployments for evaluation against specified conditions. The first and fourth cases address latency considerations, while the second and third examine availability and governance. A failure to meet a latency requirement does not inherently invalidate the objectives related to availability or governance. These recommendations present conditional design guidance rather than verified deployment results.

First, \textit{high-volume, reductive telemetry}: the raw volume produced per aggregation window exceeds the threshold $S^{*}$ of Equation~(\ref{eq:sstar}), which at the best measured reduction ratio and the baseline uplink is a few hundred kilobytes per window and grows in proportion to the uplink bandwidth and to $1/(1-\rho)$. Vehicle-fleet telemetry \cite{grzesik2022onedge} and anomaly-only transmission \cite{karadas2026anomaly} are the two workload profiles for which the reduction ratios marked in Figure~\ref{fig:aggbreak} were measured; machine telemetry in a smart factory, the first scenario of Table~\ref{tab:scenarios}, has the same shape once its own per-window volume and reduction ratio are known. Workloads that keep far less than they sample---vibration or video monitoring, for example---would lie further inside the envelope, but no measured reduction ratio for them is cited here, so that placement is a conjecture to check against Equation~(\ref{eq:sstar}). The gain is in wide-area volume for any $\rho < 1$ and, above $S^{*}$, in latency as well; it does not require the edge node to be faster than the cloud.

Second, consider systems that must remain operational even when disconnected from the wide-area network: factories, vehicles, field clinics, and remote industrial installations where local functions cannot be interrupted by backhaul failures. The primary objective in this context is availability, a requirement that the latency model does not address. As stated in hypothesis H3, C0 and C1 operations can be admitted and committed locally during cloud disconnection under a pre-authorized local contract that remains valid for that period, subject to the durability and conflict-handling requirements of Section~\ref{sec:consistency}; Algorithm~\ref{alg:reint} specifies the procedure for site reintegration. This capability is a design-level provision, as outlined in Table~\ref{tab:hyp}. The resulting availability metrics are among the performance measurements assigned to a prototype in Appendix~\ref{sec:bench}.

Third, \textit{data that may not leave its domain}: deployments in which privacy, data-residency, or sector regulation forbids moving raw records across sites or borders, as in healthcare field monitoring, cross-jurisdiction operations, and regulated industrial data. The policy filter of Algorithm~\ref{alg:plan} rejects a non-compliant plan before it is costed, and Proposition~\ref{prop:filter} shows that it never discards a policy-valid placement; compliance is decided at planning time instead of being retrofitted onto an unaware optimizer, the case in which Pradhan et al.\ measure the planning overhead \cite{pradhan2026compliance}. Here the objective is enforcement of the modeled site restrictions. Proposition~\ref{prop:filter} does not establish compliance with arbitrary regulations or correctness of execution-time enforcement.

Fourth, \textit{read latency, under three conditions at once}: execution at the low end of the published DBMS range, catalog access whose cost stays within the bound of Equation~(\ref{eq:threshold}), and a workload in which globally coordinated operations are rare, since the mean-latency benefit falls below 10\% once about a tenth of the workload is C3 at the baseline (Section~\ref{sec:amdahl}). This is the narrowest case: on the available paired measurements, it holds in one of four settings at the proxy catalog cost and in two of four at the 1~ms design target, so read latency should be treated as a possible bonus, not as the reason to adopt the architecture.

The exact planning branches give an additional implementation criterion: the \emph{operator graph}, rather than the physical site topology, must be a forest with slack capacities, or at most two admissible sites must survive with slack capacities; a single admissible site instead requires a direct capacity check (Corollary~\ref{cor:tiers}). The smart-city scenario assumes a hierarchical aggregation query with this operator structure. District, regional, and cloud tiers alone do not establish tractability. For a prospective deployment, check the relevant query graph and capacities, per-window volume against $S^{*}$, the read/C3 mixture against $\varphi$, and measured catalog cost against the read-path budget. A shared declarative interface across domains remains a design benefit to evaluate separately.

\subsection{When EA-DBMS Does Not Help}\label{sec:whennot}

The latency models identify four unfavorable regimes. First, edge-local reads do not improve latency when $T_{\mathrm{local}}+T_{\mathrm{cat}}$ reaches or exceeds the right-hand side of Equation~(\ref{eq:threshold}). At the 10~ms proxy catalog cost, three of the four paired network scenarios have no winning execution time in the published 15--81~ms range. Second, increasing actual catalog-access cost can exhaust that budget; local caching is one possible remedy, but the inequality does not require an in-process implementation. Third, below $S^{*}$, hierarchical reduction does not improve latency under the aggregation model and its fixed-compute assumption A4, although it can still reduce transferred volume. Fourth, under A7 and the local-read/C3 mixture, the baseline mean-latency reduction falls below 10\% once $\varphi>0.0959$. These results qualify latency expectations; they do not rule out deployment for disconnected availability or admissible data placement.

\subsection{Threats to Validity}\label{sec:threats}

\textit{Construct validity.} The model's construct commitments are specified by assumptions A1 through A7 in Section~\ref{sec:querypath}. A1a favors the cloud-only baseline by omitting the cost of maintaining its data copy. Under A2, any unremoved overlap between the execution-time input and the separately charged catalog work would overestimate edge latency; neither the overlap nor the true incremental PADEC cost has been measured. A4 favors the edge at larger payload sizes by holding computation time fixed. A7 has \textit{no} known direction, since the sign of $L^{\mathrm{inc}}_{ec} - L^{\mathrm{tr}}_{ec}$ is not established by the measurements used in this study. A1b establishes a distinct baseline for the aggregation comparison, separate from the baseline defined by A1a for the read comparison; these two baselines should not be conflated. For three parameters, A6 substitutes measurements of the access path in place of direct measurements for the edge-site and cloud-to-client paths. Equation~(\ref{eq:amdahl}) also assumes that all non-C3 operations correspond to edge-local reads.

\textit{Internal validity.} The parameter values compiled in Table~\ref{tab:params} originate from measurements conducted across distinct systems, at various times, and using different methodological approaches; they are subsequently synthesized into a single, unified deployment scenario. Any baseline values that fall strictly within a specified range represent deliberate selections by the authors rather than empirical observations. Among the sixteen parameters, eight are not construct-matched, a status that is explicitly indicated. Four of these are designated as \textsc{proxy} parameters: $T_{\mathrm{cat}}$ uses the cost of a catalog \textit{commit} operation as a substitute for the \textit{lookup} cost required by the model, while $L^{\mathrm{tr}}_{ec}$, $B_{ec}$, and $B_{cd}$ employ measurements from client and access-path data in place of the edge-site-to-cloud and cloud-to-client paths, as stipulated by assumption A6. Another four are categorized as \textsc{assumed}: $T_{\mathrm{cloud}}$, which is represented by a scenario range bounded by two non-comparable measurements, along with $T_{\mathrm{merge}}$, $S_{\mathrm{result}}$, and $S_{\mathrm{raw}}$. Within this group, $T_{\mathrm{cloud}}$, $S_{\mathrm{result}}$, and $S_{\mathrm{raw}}$ are subjected to parameter sweeps, whereas $T_{\mathrm{merge}}$ remains fixed. The analysis in Section~\ref{sec:sensitivity} demonstrates that $T_{\mathrm{cat}}$ and $T_{\mathrm{cloud}}$ exhibit the broadest \textit{scenario spans} among the parameters not classified as \textsc{direct}, with the \textsc{direct} parameter $T_{\mathrm{local}}$ ranking as the second widest overall. These spans reflect chosen scenarios rather than calibrated measurement uncertainty.

\textit{External validity.} The network measurements presented here are geographically and temporally specific. The data for edge platform deployments is drawn primarily from installations in China and North America. Furthermore, edge latency is known to vary by a factor of two to two and a half between peak and off-peak periods, to be dependent on specific inter-ISP routing paths, and, somewhat counterintuitively, does not always decrease monotonically with geographical distance. For instance, sites within a 10 km radius can occasionally exhibit higher latency than those located 20 to 30 km away \cite{zhang2023howfar}. Consequently, the break-even thresholds identified should be recalculated for each specific target deployment rather than being directly adopted from the values in Table~\ref{tab:params}.

\textit{Conclusion validity.} The complexity findings detailed in Section~\ref{sec:complexity} represent worst-case analyses for a formal decision problem. They do not indicate that practical problem instances are computationally hard. In many realistic scenarios, query plans are trees, the number of candidate placement sites can be limited, and the application of a policy filter may constrain many instances to the tractable cases outlined in Corollary~\ref{cor:tiers}. The results therefore establish only that a placement planner cannot be generally assumed to identify optimal solutions in polynomial time. The comparison in Table~\ref{tab:priorart} relies on published descriptions: a question mark indicates that the cited source does not establish the feature, while D denotes specified design coverage for EA-DBMS. Neither designation is a comparative runtime result.

\subsection{Implementation Paths}

Multiple implementation strategies align with the proposed architecture. These include augmenting a conventional relational database management system with catalog and synchronization components designed for edge environments, constructing a middleware abstraction layer above existing edge-local database engines, or first specializing the system for time-series data workloads before pursuing broader generalization. The sensitivity analysis makes low catalog-access cost a priority. An embedded cache with epoch-based invalidation is one candidate implementation; a service-based design is also compatible if its measured cost fits the same budget and its snapshot guarantees hold. The catalog measurements discussed above motivate implementation choices but do not establish whether a PADEC lookup meets Equation~(\ref{eq:threshold}). This requires direct measurement of the implemented lookup under the intended workload.

\subsection{Limitations}\label{sec:limitations}
First, the evaluation establishes conditional predictions for the parameter scenarios in Table~\ref{tab:params}. System-level measurements are the next validation step, following the protocol in Appendix~\ref{sec:bench}. Eight model parameters are construct-matched, four are proxies, and four are assumed. Second, the analytical model omits several practical factors, including contention, detailed disk I/O behavior, cache effects, serialization overhead, queueing dynamics, and variable network conditions. Third, as the architectural specification does not mandate a specific conflict-resolution mechanism, convergence of replica values in Algorithm~\ref{alg:reint} relies on an unspecified component, and termination of a successful invocation assumes finite completion of external calls. Fourth, the analysis does not establish formal guarantees of serializability, linearizability, or causal consistency for transactions spanning the global scope. Fifth, the architectural framework yields minimal latency improvement for workloads predominantly composed of globally coordinated transactions; Section~\ref{sec:amdahl} provides a quantitative assessment of this limited benefit. Sixth, the provided complexity results pertain to worst-case scenarios and offer no insight into the characteristics of problem instances encountered in practical deployments. A thorough empirical investigation into the hardness of such instances, considering realistic query plan structures, site counts, and capacity configurations, represents a remaining open question. Seventh, the adopted epoch model explicitly prohibits local modifications to schema or policy during periods of disconnection. This imposes a tangible constraint on system autonomy that subsequent designs may seek to relax.

\FloatBarrier
\section{Conclusions}\label{sec:conclusions}

The architectural novelty identified by the bounded comparison is a shared representation of replica freshness, consistency classes, and governance restrictions used across operator placement, local transaction admission, and reintegration. PADEC makes these dependencies explicit within one DBMS metadata interface. The worked example shows how joint admissibility constrains cost-based placement and how resource capacity determines whether the remaining candidate can host the operator.

The formal contribution lies in the mapping from catalog constraints to the Policy-Constrained Operator Placement (PCOP) problem and its complexity boundaries. Standard reductions establish that feasibility is strongly NP-complete for binding capacity constraints and a variable number of sites. For any fixed site count of two or more, the problem is ordinarily NP-complete. Cost minimization is shown to be NP-hard for instances with slack capacities across three or more sites. Exact solutions are achievable for scenarios involving a single admissible site, slack-capacity forest-structured plans, and slack-capacity instances with exactly two sites. The general repair branch operates as a heuristic; its failure does not constitute a proof of infeasibility. The guarantees for routing and reintegration are contingent upon the specified metadata and execution assumptions, rather than constituting a proof of compliance with arbitrary policies or global transaction correctness.

The numerical contribution is a reproducible set of conditional trade-offs. At a 10~ms proxy catalog cost, the model predicts a read-latency benefit in one of four paired network scenarios, at the low end of the published DBMS execution-time range. A 1~ms assumed catalog target extends this to two of four. With baseline inputs, reductive aggregation crosses its volume threshold at approximately 401~kB per window for $\rho=0.189$; the threshold increases as reduction becomes weaker. Under A7, the modeled mixture of local reads and C3 operations retains less than a 10\% mean-latency improvement once $\varphi>0.0959$. These are model predictions, not measured EA-DBMS speedups.

The practical candidates are high-volume reductive telemetry, local functions that must continue during disconnection, and processing restricted to permitted data domains. Latency thresholds guide the first use case and the read path; availability and governance require their own validation. Catalog lookup latency and the execution time of the same query on edge and cloud are the first measurements needed to replace the most consequential proxies and assumptions. Appendix~\ref{sec:bench} maps this validation work to workloads and metrics. The architecture, exact subclasses, and analytical thresholds provide a concrete basis for that evaluation.

\statement{Supplementary Materials}{The following supporting information can be downloaded at \href{https://www.mdpi.com/article/10.3390/fi18100543/s1}{the journal website}: File S1: \texttt{eadbms\_model.py}, the analytical model with per-parameter provenance and construct-match annotations, which generates Figures~\ref{fig:readbreak}--\ref{fig:sensitivity} and the numerical results of Section~\ref{sec:numerical}; File S2: \texttt{model\_results.json}, the calculated output of File S1; File S3: \texttt{verify\_worked\_example.py}, the check of the worked example of Section~\ref{sec:worked}; File S4: \texttt{README.md} and \texttt{requirements.txt}, reproduction instructions and the package versions used. No public repository DOI is claimed. }
\statement{Author Contributions}{Conceptualization, D.T. and T.P.; methodology, D.T. and T.P.; software, D.T.; validation, D.T.; formal analysis, D.T.; investigation, D.T.; visualization, D.T.; writing---original draft preparation, D.T.; writing---review and editing, D.T. and T.P.; supervision, T.P. All authors have read and agreed to the published version of the manuscript.}
\statement{Funding}{This research received no external funding.}

\statement{Data Availability Statement}{No new experimental data are reported. Scenario inputs derive from the published sources cited in Table~\ref{tab:params}, documented proxies, or explicit assumptions, as labeled there. The numerical supplement provides the analysis code, calculated results, and reproduction instructions.}
\statement{Acknowledgments}{During manuscript preparation, the authors used OpenAI GPT-5.5 for substantive manuscript editing, LaTeX preparation, and computational checks. Both authors subsequently checked and revised the assisted material and accept responsibility for the complete manuscript.}
\statement{Conflicts of Interest}{The authors declare no conflicts of interest.}

\section*{Abbreviations}
{\small
The following abbreviations are used in this manuscript:\par\smallskip

\noindent
\begin{tabular}{@{}ll}
ACID & Atomicity, Consistency, Isolation, Durability\\
DBMS & Database Management System\\
EA-DBMS & Edge-Aware Database Management System\\
IoT & Internet of Things\\
ISP & Internet Service Provider\\
LTE & Long-Term Evolution\\
MEC & Multi-Access Edge Computing\\
MQTT & Message Queuing Telemetry Transport\\
NP & Nondeterministic Polynomial Time\\
OLTP & Online Transaction Processing\\
PADEC & Policy-Aware Distributed Edge Catalog\\
PCOP & Policy-Constrained Operator Placement\\
RDF & Resource Description Framework\\
RTT & Round-Trip Time\\
SPARQL & SPARQL Protocol and RDF Query Language\\
SQL & Structured Query Language\\
URLLC & Ultra-Reliable Low-Latency Communication\\
WAL & Write-Ahead Log\\
YCSB & Yahoo! Cloud Serving Benchmark\\
\end{tabular}}

\appendix
\setcounter{table}{0}
\renewcommand{\thetable}{A\arabic{table}}
\renewcommand{\theHtable}{appendix.\arabic{table}}
\FloatBarrier
\section{Benchmarking Protocol for a Future Prototype}\label{sec:bench}

Future implementation efforts should incorporate evaluation across both DBMS and edge-computing workload domains. The TPC-C, TPC-H, and TPC-DS specifications establish reference benchmarks for transaction processing and decision support systems~\cite{tpcc2010,tpch2022,tpcds2024}, while TPCx-IoT extends this family to IoT gateway contexts \cite{poess2018tpcxiot}. YCSB continues to serve as the standard for evaluating cloud-serving and key-value store workloads \cite{cooper2010ycsb}, and EdgeBench provides a framework for workflow-level edge system assessment \cite{yang2024edgebench}. Table~\ref{tab:benchmarks} illustrates the mapping of these evaluation targets to candidate workloads and indicates the specific model quantity each workload would validate or challenge.

\begin{table}[!htbp]
\centering\small
\caption{Benchmark protocol for a future EA-DBMS prototype. The right-hand column names the model quantity each target measures, so that the predictions of Section~\ref{sec:numerical} can be confirmed or refuted.}\label{tab:benchmarks}

\begin{tabularx}{\textwidth}{
  >{\raggedright\arraybackslash}m{0.29\textwidth}
  >{\raggedright\arraybackslash}X
  >{\raggedright\arraybackslash}m{0.18\textwidth}
}
\toprule
\textbf{Evaluation Target} & \textbf{Candidate Workload or Metric} & \textbf{Model Quantity} \\
\midrule
Catalog layer (first priority) & Incremental PADEC \textit{lookup} and validation latency on the query path, separated from native DBMS metadata work, catalog commit, and propagation delay & $T_{\mathrm{cat}}$ \\
Local OLTP transactions & TPC-C-inspired local and coordinated transaction workload & $T_{\mathrm{commit}}$, $\varphi$ \\
Analytical query processing & TPC-H- or TPC-DS-inspired local, edge-partitioned, and edge--cloud hybrid queries, run on \textit{both} edge and cloud hardware & $T_{\mathrm{local}}$, $T_{\mathrm{cloud}}$ \\
IoT ingestion and gateway analytics & TPCx-IoT-inspired ingestion and real-time analytic query workload & $\rho$ \\
Key-value serving and synchronization & YCSB-inspired reads, writes, scans, and update-heavy synchronization & $T_{\mathrm{sync}}$ \\
Edge workflow behavior & EdgeBench-inspired workflow-level and function-level metrics & --- \\
Synchronization layer & Replication delay, convergence time, conflict frequency, stale-read duration & $T_{\mathrm{sync}}$ \\
Recovery subsystem & Restart time, log replay time, reintegration time, freshness restoration time & Algorithm~\ref{alg:reint} \\
Query planner & Plan-selection overhead, share of policy-invalid plans rejected, share of instances taking an exact branch of Algorithm~\ref{alg:plan} & Corollary~\ref{cor:tiers} \\
\bottomrule
\end{tabularx}

\end{table}

Relevant performance metrics encompass median and tail latency ($p_{50}$, $p_{95}$, $p_{99}$), throughput, synchronization delay, data staleness, conflict rate, system availability, recovery time, and network bytes transferred. Initial empirical validation should begin with a minimal PADEC component that exposes catalog lookup, epoch updates, and admissible-site construction. Correctness checks should exercise governance, freshness, consistency, and unavailable metadata. Instrumented runs should separate native DBMS metadata work from incremental PADEC lookup and validation, alongside matched runs with PADEC disabled; catalog writes and metadata propagation should be measured separately to avoid counting the same work twice. A paired edge--cloud evaluation should then execute the same query over identical data, verify equivalent results, and report hardware, resource limits, network conditions, and repeated latency measurements. These measurements would provide implementation-specific values for catalog access and matched local and remote execution times.

\FloatBarrier


\begin{thebibliography}{99}

\bibitem[Shi et al.(2016)]{shi2016edge}
Shi, W.; Cao, J.; Zhang, Q.; Li, Y.; Xu, L. Edge computing: Vision and challenges. \emph{IEEE Internet Things J.} \textbf{2016}, \emph{3}, 637--646. \url{https://doi.org/10.1109/JIOT.2016.2579198}.

\bibitem[Satyanarayanan(2017)]{satyanarayanan2017emergence}
Satyanarayanan, M. The emergence of edge computing. \emph{Computer} \textbf{2017}, \emph{50}, 30--39. \url{https://doi.org/10.1109/MC.2017.9}.

\bibitem[Varghese et al.(2016)]{varghese2016challenges}
Varghese, B.; Wang, N.; Barbhuiya, S.; Kilpatrick, P.; Nikolopoulos, D.S. Challenges and opportunities in edge computing. In {Proceedings of the 2016 IEEE International Conference on Smart Cloud (SmartCloud)}, New York, NY, USA, 18--20 November 2016; pp. 20--26. \url{https://doi.org/10.1109/SmartCloud.2016.18}.

\bibitem[Bonomi et al.(2012)]{bonomi2012fog}
Bonomi, F.; Milito, R.; Zhu, J.; Addepalli, S. Fog computing and its role in the Internet of Things. In {Proceedings of the First Edition of the MCC Workshop on Mobile Cloud Computing}, Helsinki, Finland, 17 August 2012; pp. 13--16. \url{https://doi.org/10.1145/2342509.2342513}.

\bibitem[Naha et al.(2018)]{naha2018fog}
Naha, R.K.; Garg, S.; Georgakopoulos, D.; Jayaraman, P.P.; Gao, L.; Xiang, Y.; Ranjan, R. Fog computing: Survey of trends, architectures, requirements, and research directions. \emph{IEEE Access} \textbf{2018}, \emph{6}, 47980--48009. \url{https://doi.org/10.1109/ACCESS.2018.2866491}.

\bibitem[Pradhan et al.(2026)]{pradhan2026compliance}
Pradhan, A.; Karthik, S.; Shaik, I.; Vivek, S. Compliance in databases: A study of structural policies and query optimization. In {Proceedings of the Workshop on Secure and Private Data Management (SeQureDB '26), Co-Located with ACM SIGMOD/PODS 2026}, Bengaluru, India, 31 May 2026. Available online: \url{https://arxiv.org/abs/2604.15861} (accessed on 28 July 2026).

\bibitem[Tan et al.(2026)]{tan2026crossdomain}
Tan, H.; Fang, C.; Shen, J.; Bhuiyan, Z.A.; Wu, Q.M.J. Cross-domain heterogeneous data aggregation with dynamic group key agreement for hybrid satellite networks. \emph{IEEE Trans. Dependable Secur. Comput.} \textbf{2026}, \emph{23}, 4830--4844. \url{https://doi.org/10.1109/TDSC.2025.3649054}.

\bibitem[Sourav et al.(2026)]{sourav2026healthcare}
Sourav; Ali, R.; Obaidat, M.S. Secure and efficient lattice-based signcryption for blockchain-enabled IoT healthcare. \emph{IEEE Trans. Dependable Secur. Comput.} \textbf{2026}, \emph{23}, 356--367. \url{https://doi.org/10.1109/TDSC.2025.3605734}.

\bibitem[Abadi et al.(2020)]{abadi2020anylog}
Abadi, D.J.; Arden, O.; Nawab, F.; Shadmon, M. AnyLog: A grand unification of the Internet of Things. In {Proceedings of the 10th Annual Conference on Innovative Data Systems Research (CIDR 2020)}, Amsterdam, The Netherlands, 12--15 January 2020. Available online: \url{https://www.cidrdb.org/cidr2020/papers/p9-abadi-cidr20.pdf} (accessed on 28 July 2026).

\bibitem[Nawab and Shadmon(2024)]{nawab2024tipping}
Nawab, F.; Shadmon, M. The tipping point of edge-cloud data management. In {Proceedings of the 14th Annual Conference on Innovative Data Systems Research (CIDR 2024)}, Chaminade, CA, USA, 14--17 January 2024. Available online: \url{https://www.cidrdb.org/cidr2024/papers/p71-nawab.pdf} (accessed on 28 July 2026).

\bibitem[Xu et al.(2018)]{xu2018queryguard}
Xu, R.; Palanisamy, B.; Joshi, J. QueryGuard: Privacy-preserving latency-aware query optimization for edge computing. In {Proceedings of the 2018 17th IEEE International Conference on Trust, Security and Privacy in Computing and Communications (TrustCom/BigDataSE)}, New York, NY, USA, 31 July--3 August 2018; pp. 1097--1106. \url{https://doi.org/10.1109/TrustCom/BigDataSE.2018.00153}.

\bibitem[Beedkar et al.(2021)]{beedkar2021compliant}
Beedkar, K.; Brekardin, D.; Quian{\'e}-Ruiz, J.-A.; Markl, V. Compliant geo-distributed data processing in action. \emph{Proc. VLDB Endow.} \textbf{2021}, \emph{14}, 2843--2846. \url{https://doi.org/10.14778/3476311.3476359}.

\bibitem[Amiri et al.(2003)]{amiri2003dbproxy}
Amiri, K.; Park, S.; Tewari, R.; Padmanabhan, S. DBProxy: A dynamic data cache for Web applications. In {Proceedings of the 19th International Conference on Data Engineering (ICDE 2003)}, Bangalore, India, 5--8 March 2003; pp. 821--831. \url{https://doi.org/10.1109/ICDE.2003.1260881}.

\bibitem[Andriulo et al.(2024)]{andriulo2024edgecloud}
Andriulo, F.C.; Fiore, M.; Mongiello, M.; Traversa, E.; Zizzo, V. Edge computing and cloud computing for Internet of Things: A review. \emph{Informatics} \textbf{2024}, \emph{11}, 71. \url{https://doi.org/10.3390/informatics11040071}.

\bibitem[Xu et al.(2021)]{xu2021edge}
Xu, M.; Fu, Z.; Ma, X.; Zhang, L.; Li, Y.; Qian, F.; Wang, S.; Li, K.; Yang, J.; Liu, X. From cloud to edge: A first look at public edge platforms. In {Proceedings of the 21st ACM Internet Measurement Conference (IMC '21)}, Virtual Event, 2--4 November 2021; pp.~37--53. \url{https://doi.org/10.1145/3487552.3487815}.

\bibitem[Charyyev et al.(2020)]{charyyev2020latency}
Charyyev, B.; Arslan, E.; Gunes, M.H. Latency comparison of cloud datacenters and edge servers. In {Proceedings of the GLOBECOM 2020---2020 IEEE Global Communications Conference}, Taipei, Taiwan, 7--11 December 2020; pp. 1--6. \url{https://doi.org/10.1109/GLOBECOM42002.2020.9322406}.

\bibitem[Corneo et al.(2021)]{corneo2021clouds}
Corneo, L.; Eder, M.; Mohan, N.; Zavodovski, A.; Bayhan, S.; Wong, W.; Gunningberg, P.; Kangasharju, J.; Ott, J. Surrounded by the clouds: A comprehensive cloud reachability study. In {Proceedings of the Web Conference 2021 (WWW '21)}, Ljubljana, Slovenia, 19--23 April 2021; pp. 295--304. \url{https://doi.org/10.1145/3442381.3449854}.

\bibitem[Ingabire et al.(2024)]{ingabire2024clearing}
Ingabire, R.; Bazco-Nogueras, A.; Mancuso, V.; Contreras, L.M.; Folgueira, J. Clearing clouds from the horizon: Latency characterization of public cloud service platforms. In {Proceedings of the 2024 33rd International Conference on Computer Communications and Networks (ICCCN)}, Kailua-Kona, HI, USA, 29--31 July 2024; pp. 1--9. \url{https://doi.org/10.1109/ICCCN61486.2024.10637605}.

\bibitem[Fezeu et al.(2023)]{fezeu2023mmwave}
Fezeu, R.A.K.; Ramadan, E.; Ye, W.; Minneci, B.; Xie, J.; Narayanan, A.; Hassan, A.; Qian, F.; Zhang, Z.-L.; Chandrashekar, J.; et al. An in-depth measurement analysis of 5G mmWave PHY latency and its impact on end-to-end delay. In \emph{Passive and Active Measurement, Proceedings of the 24th International Conference (PAM 2023), Virtual Event, 21--23 March 2023}; Lecture Notes in Computer Science, Volume 13882; Springer: Cham, Switzerland, 2023; pp. 284--312. \url{https://doi.org/10.1007/978-3-031-28486-1_13}.

\bibitem[Pipan et al.(2026)]{pipan2026performance}
Pipan, M.; \v{S}imic, M.; Herakovi\v{c}, N. Performance benchmarking of 5G SA and NSA networks for wireless data transfer. \emph{J. Sens. Actuator Netw.} \textbf{2026}, \emph{15}, 18. \url{https://doi.org/10.3390/jsan15010018}.

\bibitem[Ansari et al.(2022)]{ansari2022performance}
Ansari, J.; Andersson, C.; de Bruin, P.; Farkas, J.; Grosjean, L.; Sachs, J.; Torsner, J.; Varga, B.; Harutyunyan, D.; K{\"o}nig, N.; et al. Performance of 5G trials for industrial automation. \emph{Electronics} \textbf{2022}, \emph{11}, 412. \url{https://doi.org/10.3390/electronics11030412}.

\bibitem[Grzesik and Mrozek(2020)]{grzesik2020comparative}
Grzesik, P.; Mrozek, D. Comparative analysis of time series databases in the context of edge computing for low power sensor networks. In \emph{Computational Science---ICCS 2020, Proceedings of the 20th International Conference, Part V, Amsterdam, The Netherlands, 3--5 June 2020}; Lecture Notes in Computer Science, Volume 12141; Springer: Cham, Switzerland, 2020; pp. 371--383. \url{https://doi.org/10.1007/978-3-030-50426-7_28}.

\bibitem[Kohn et al.(2022)]{kohn2022duckdbwasm}
Kohn, A.; Moritz, D.; Raasveldt, M.; M{\"u}hleisen, H.; Neumann, T. DuckDB-Wasm: Fast analytical processing for the web. \emph{Proc. VLDB Endow.} \textbf{2022}, \emph{15}, 3574--3577. \url{https://doi.org/10.14778/3554821.3554847}.

\bibitem[Corbett et al.(2012)]{corbett2012spanner}
Corbett, J.C.; Dean, J.; Epstein, M.; Fikes, A.; Frost, C.; Furman, J.J.; Ghemawat, S.; Gubarev, A.; Heiser, C.; Hochschild, P.; et al. Spanner: Google's globally-distributed database. In {Proceedings of the 10th USENIX Symposium on Operating Systems Design and Implementation (OSDI '12)}, Hollywood, CA, USA, 8--10 October 2012; pp. 251--264.

\bibitem[Sonbol et al.(2020)]{sonbol2020edgekv}
Sonbol, K.; {\"O}zkasap, {\"O}.; Al-Oqily, I.; Aloqaily, M. EdgeKV: Decentralized, scalable, and consistent storage for the edge. \emph{J. Parallel Distrib. Comput.} \textbf{2020}, \emph{144}, 28--40. \url{https://doi.org/10.1016/j.jpdc.2020.05.009}.

\bibitem[Cooper et al.(2010)]{cooper2010ycsb}
Cooper, B.F.; Silberstein, A.; Tam, E.; Ramakrishnan, R.; Sears, R. Benchmarking cloud serving systems with YCSB. In {Proceedings of the 1st ACM Symposium on Cloud Computing}, Indianapolis, IN, USA, 10--11 June 2010; pp. 143--154. \url{https://doi.org/10.1145/1807128.1807152}.

\bibitem[Wang et al.(2020)]{wang2020iotdb}
Wang, C.; Huang, X.; Qiao, J.; Jiang, T.; Rui, L.; Zhang, J.; Kang, R.; Feinauer, J.; McGrail, K.A.; Wang, P.; et al. Apache IoTDB: Time-series database for Internet of Things. \emph{Proc. VLDB Endow.} \textbf{2020}, \emph{13}, 2901--2904. \url{https://doi.org/10.14778/3415478.3415504}.

\bibitem[Wang et al.(2023)]{wang2023iotdb}
Wang, C.; Qiao, J.; Huang, X.; Song, S.; Hou, H.; Jiang, T.; Rui, L.; Wang, J.; Sun, J. Apache IoTDB: A time series database for IoT applications. \emph{Proc. ACM Manag. Data} \textbf{2023}, \emph{1}, 195. \url{https://doi.org/10.1145/3589775}.

\bibitem[Cui et al.(2023)]{cui2023tscabinet}
Cui, S.; Wang, H.; Liu, X.; Tian, Z.; Ding, X. TS-Cabinet: Hierarchical storage for cloud-edge-end time-series database. \emph{arXiv} \textbf{2023}, arXiv:2302.12976. Available online: \url{https://arxiv.org/abs/2302.12976} (accessed on 28 July 2026).

\bibitem[Zhao et al.(2024)]{zhao2024tsfile}
Zhao, X.; Qiao, J.; Huang, X.; Wang, C.; Song, S.; Wang, J. Apache TsFile: An IoT-native time series file format. \emph{Proc. VLDB Endow.} \textbf{2024}, \emph{17}, 4064--4076. \url{https://doi.org/10.14778/3685800.3685827}.

\bibitem[Tang et al.(2025)]{tang2025improving}
Tang, Y.; Zhang, F.; Guan, J.; Tian, Y.; Huang, X.; Wang, C.; Wang, J.; Du, X. Improving time series data compression in Apache IoTDB. \emph{Proc. VLDB Endow.} \textbf{2025}, \emph{18}, 3406--3420. \url{https://doi.org/10.14778/3748191.3748204}.

\bibitem[Yang et al.(2019)]{yang2019edgedb}
Yang, Y.; Cao, Q.; Jiang, H. EdgeDB: An efficient time-series database for edge computing. \emph{IEEE Access} \textbf{2019}, \emph{7}, 142295--142307. \url{https://doi.org/10.1109/ACCESS.2019.2943876}.

\bibitem[Paparrizos et al.(2021)]{paparrizos2021vergedb}
Paparrizos, J.; Liu, C.; Barbarioli, B.; Hwang, J.; Edian, I.; Elmore, A.J.; Franklin, M.J.; Krishnan, S. VergeDB: A database for IoT analytics on edge devices. In {Proceedings of the 11th Annual Conference on Innovative Data Systems Research (CIDR 2021)}, Virtual Event, 11--15 January 2021. Available online: \url{https://www.cidrdb.org/cidr2021/papers/cidr2021_paper11.pdf} (accessed on 28 July 2026).

\bibitem[Jensen et al.(2023)]{jensen2023modelardb}
Jensen, S.K.; Thomsen, C.; Pedersen, T.B. ModelarDB: Integrated model-based management of time series from edge to cloud. In \emph{Transactions on Large-Scale Data- and Knowledge-Centered Systems LIII}; Lecture Notes in Computer Science, Volume 13840; Springer: Berlin/Heidelberg, Germany, 2023; pp. 1--33. \url{https://doi.org/10.1007/978-3-662-66863-4_1}.

\bibitem[Atwal et al.(2024)]{atwal2024motherduck}
Atwal, R.; Boncz, P.; Boyd, R.; Courtney, A.; D{\"o}hmen, T.; Gerlinghoff, F.; Huang, J.; Hwang, J.; Hyde, R.; Felder, E.; et al. MotherDuck: DuckDB in the cloud and in the client. In {Proceedings of the 14th Annual Conference on Innovative Data Systems Research (CIDR 2024)}, Santa Cruz, CA, USA, 14--17 January 2024. Available online: \url{https://www.cidrdb.org/cidr2024/papers/p46-atwal.pdf} (accessed on 28 July 2026).

\bibitem[Garg et al.(2020)]{garg2020torquedb}
Garg, D.; Shirolkar, P.; Shukla, A.; Simmhan, Y. TorqueDB: Distributed querying of time-series data from edge-local storage. In \emph{Euro-Par 2020: Parallel Processing, Warsaw, Poland (Virtual Event), 24--28 August 2020}; Lecture Notes in Computer Science, Volume 12247; Springer: Cham, Switzerland, 2020; pp. 281--295. \url{https://doi.org/10.1007/978-3-030-57675-2_18}.

\bibitem[Zhao et al.(2025)]{zhao2025cedscan}
Zhao, C.; Wang, H.; Zhang, K.; Li, H.; Zhang, Y.; Zhang, J.; Gu, K.; Tian, Y.; Huang, X.; Xu, J. Efficient cloud-edge-device query execution based on collaborative scan operator. \emph{arXiv} \textbf{2025}, arXiv:2508.15285. Available online: \url{https://arxiv.org/abs/2508.15285} (accessed on 28 July 2026).

\bibitem[Ma et al.(2026)]{ma2026sparql}
Ma, S.; Peng, P.; Zhou, X.; {\"O}zsu, M.T.; Zou, L.; Chen, G.
Efficient cloud-edge collaborative approaches to SPARQL queries over
large RDF graphs. In {Proceedings of the 2026 IEEE 42nd
International Conference on Data Engineering (ICDE)},
Montr{\'e}al, QC, Canada, 4--8 May 2026; pp. 1463--1476.
\url{https://doi.org/10.1109/ICDE65706.2026.00113}.

\bibitem[Xia et al.(2022)]{xia2022datastation}
Xia, S.; Zhu, Z.; Zhu, C.; Zhao, J.; Chard, K.; Elmore, A.J.; Foster, I.; Franklin, M.; Krishnan, S.; Castro Fernandez, R. Data Station: Delegated, trustworthy, and auditable computation to enable data-sharing consortia with a data escrow. \emph{Proc. VLDB Endow.} \textbf{2022}, \emph{15}, 3172--3185. \url{https://doi.org/10.14778/3551793.3551861}.

\bibitem[Kossmann(2000)]{kossmann2000state}
Kossmann, D. The state of the art in distributed query processing. \emph{ACM Comput. Surv.} \textbf{2000}, \emph{32}, 422--469. \url{https://doi.org/10.1145/371578.371598}.

\bibitem[Ibaraki and Kameda(1984)]{ibaraki1984optimal}
Ibaraki, T.; Kameda, T. On the optimal nesting order for computing N-relational joins. \emph{ACM Trans. Database Syst.} \textbf{1984}, \emph{9}, 482--502. \url{https://doi.org/10.1145/1270.1498}.

\bibitem[Stone(1977)]{stone1977multiprocessor}
Stone, H.S. Multiprocessor scheduling with the aid of network flow algorithms. \emph{IEEE Trans. Softw. Eng.} \textbf{1977}, \emph{SE-3}, 85--93. \url{https://doi.org/10.1109/TSE.1977.233840}.

\bibitem[Dahlhaus et al.(1994)]{dahlhaus1994complexity}
Dahlhaus, E.; Johnson, D.S.; Papadimitriou, C.H.; Seymour, P.D.; Yannakakis, M. The complexity of multiterminal cuts. \emph{SIAM J. Comput.} \textbf{1994}, \emph{23}, 864--894. \url{https://doi.org/10.1137/S0097539792225297}.

\bibitem[Cardellini et al.(2016)]{cardellini2016optimal}
Cardellini, V.; Grassi, V.; Lo Presti, F.; Nardelli, M. Optimal operator placement for distributed stream processing applications. In {Proceedings of the 10th ACM International Conference on Distributed and Event-Based Systems (DEBS '16)}, Irvine, CA, USA, 20--24 June 2016; pp. 69--80. \url{https://doi.org/10.1145/2933267.2933312}.

\bibitem[Nardelli et al.(2019)]{nardelli2019efficient}
Nardelli, M.; Cardellini, V.; Grassi, V.; Lo Presti, F. Efficient operator placement for distributed data stream processing applications. \emph{IEEE Trans. Parallel Distrib. Syst.} \textbf{2019}, \emph{30}, 1644--1657. \url{https://doi.org/10.1109/TPDS.2019.2896115}.

\bibitem[Heinrich et al.(2024)]{heinrich2024costream}
Heinrich, R.; Binnig, C.; Kornmayer, H.; Luthra, M. Costream: Learned cost models for operator placement in edge-cloud environments. In {Proceedings of the 2024 IEEE 40th International Conference on Data Engineering (ICDE)}, Utrecht, The Netherlands, 13--16 May 2024; pp. 96--109. \url{https://doi.org/10.1109/ICDE60146.2024.00015}.

\bibitem[Gupta et al.(2017)]{gupta2017ifogsim}
Gupta, H.; Vahid Dastjerdi, A.; Ghosh, S.K.; Buyya, R. iFogSim: A toolkit for modeling and simulation of resource management techniques in the Internet of Things, Edge and Fog computing environments. \emph{Softw. Pract. Exp.} \textbf{2017}, \emph{47}, 1275--1296. \url{https://doi.org/10.1002/spe.2509}.

\bibitem[Ferreira et al.(2024)]{ferreira2024databases}
Ferreira, L.M.M.; Coelho, F.; Pereira, J. Databases in edge and fog environments: A survey. \emph{ACM Comput. Surv.} \textbf{2024}, \emph{56}, 285. \url{https://doi.org/10.1145/3666001}.

\bibitem[Taft et al.(2020)]{taft2020cockroachdb}
Taft, R.; Sharif, I.; Matei, A.; VanBenschoten, N.; Lewis, J.; Grieger, T.; Niemi, K.; Woods, A.; Birzin, A.; Poss, R.; et al. CockroachDB: The resilient geo-distributed SQL database. In {Proceedings of the 2020 ACM SIGMOD International Conference on Management of Data}, Portland, OR, USA, 14--19 June 2020; pp. 1493--1509. \url{https://doi.org/10.1145/3318464.3386134}.

\bibitem[Zhang et al.(2024)]{zhang2024fast}
Zhang, Z.; Hu, H.; Zhou, X.; Tu, Y.; Qian, W.; Zhou, A. Fast commitment for geo-distributed transactions via decentralized co-coordinators. \emph{Proc. VLDB Endow.} \textbf{2024}, \emph{17}, 2555--2567. \url{https://doi.org/10.14778/3675034.3675046}.

\bibitem[Oh et al.(2025)]{oh2025treecat}
Oh, K.; Nilangekar, P.; Deshpande, A. TreeCat: Standalone catalog engine for large data systems. \emph{Proc. VLDB Endow.} \textbf{2025}, \emph{18}, 4323--4336. \url{https://doi.org/10.14778/3749646.3749696}.

\bibitem[Grzesik et al.(2022)]{grzesik2022onedge}
Grzesik, P.; Benecki, P.; Kostrzewa, D.; Shubyn, B.; Mrozek, D. On-edge aggregation strategies over industrial data produced by autonomous guided vehicles. In \emph{Computational Science---ICCS 2022, Proceedings of the 22nd International Conference, Part I, London, UK, 21--23 June 2022}; Lecture Notes in Computer Science, Volume 13350; Springer: Cham, Switzerland, 2022; pp. 488--501. \url{https://doi.org/10.1007/978-3-031-08760-8_39}.

\bibitem[Karadas and Usanmaz(2026)]{karadas2026anomaly}
Karadas, F.; Usanmaz, B. Anomaly-based data reduction for energy-efficient edge computing in IoT with LoRa. \emph{Sci. Rep.} \textbf{2026}, \emph{16}, 17684. \url{https://doi.org/10.1038/s41598-026-48086-1}.

\bibitem[Garey and Johnson(1979)]{garey1979computers}
Garey, M.R.; Johnson, D.S. \emph{Computers and Intractability: A Guide to the Theory of NP-Completeness}; W.H. Freeman: San Francisco, CA, USA, 1979; ISBN 0-7167-1045-5.

\bibitem[Zhang et al.(2023)]{zhang2023howfar}
Zhang, H.; Huang, S.; Xu, M.; Guo, D.; Wang, X.; Leung, V.C.M.; Wang, W. How far have edge clouds gone? A spatial-temporal analysis of edge network latency in the wild. In {Proceedings of the 2023 IEEE/ACM 31st International Symposium on Quality of Service (IWQoS)}, Orlando, FL, USA, 19--21 June 2023; pp. 1--10. \url{https://doi.org/10.1109/IWQOS57198.2023.10188741}.

\bibitem[Transaction Processing Performance Council(2010)]{tpcc2010}
Transaction Processing Performance Council. \emph{TPC Benchmark C, Standard Specification, Revision 5.11}; Transaction Processing Performance Council: San Francisco, CA, USA, 2010. Available online: \url{https://www.tpc.org/tpc_documents_current_versions/pdf/tpc-c_v5.11.0.pdf} (accessed on 28 July 2026).

\bibitem[Transaction Processing Performance Council(2022)]{tpch2022}
Transaction Processing Performance Council. \emph{TPC Benchmark H (Decision Support), Standard Specification, Revision 3.0.1}; Transaction Processing Performance Council: San Francisco, CA, USA, 2022. Available online: \url{https://www.tpc.org/tpch/} (accessed on 28 July 2026).

\bibitem[Transaction Processing Performance Council(2024)]{tpcds2024}
Transaction Processing Performance Council. \emph{TPC Benchmark DS, Standard Specification, Version 4.0.0}; Transaction Processing Performance Council: San Francisco, CA, USA, 2024. Available online: \url{https://www.tpc.org/tpcds/} (accessed on 28 July 2026).

\bibitem[Poess et al.(2018)]{poess2018tpcxiot}
Poess, M.; Nambiar, R.; Kulkarni, K.; Narasimhadevara, C.; Rabl, T.; Jacobsen, H.-A. Analysis of TPCx-IoT: The first industry standard benchmark for IoT gateway systems. In {Proceedings of the 2018 IEEE 34th International Conference on Data Engineering (ICDE)}, Paris, France, 16--19 April 2018; pp. 1519--1530. \url{https://doi.org/10.1109/ICDE.2018.00170}.

\bibitem[Yang et al.(2024)]{yang2024edgebench}
Yang, Q.; Jin, R.; Gandhi, N.; Ge, X.; Aghaei Khouzani, H.; Zhao, M. EdgeBench: A workflow-based benchmark for edge computing. In \emph{Advances in Information and Communication, Proceedings of the 2024 Future of Information and Communication Conference (FICC), Volume 3, Berlin, Germany, 4--5 April 2024}; Lecture Notes in Networks and Systems, Volume 921; Springer: Cham, Switzerland, 2024; pp. 150--170. \url{https://doi.org/10.1007/978-3-031-54053-0_12}.

\end{thebibliography}
\end{document}